\documentclass[journal]{IEEEtran}
\IEEEoverridecommandlockouts    

\usepackage{cite}
\usepackage{amsmath,amssymb,amsfonts,amsthm,bm}
\usepackage{graphicx}
\usepackage{textcomp}
\usepackage{xcolor}
\usepackage{booktabs}
\usepackage{multirow}
\usepackage{array}
\usepackage{tikz}
\usetikzlibrary{positioning,fit,backgrounds,arrows.meta,calc,patterns}
\usepackage{pgfplots}
\usepgfplotslibrary{groupplots}
\pgfplotsset{compat=1.18}
\usepackage[colorlinks=true,linkcolor=blue,citecolor=blue,urlcolor=blue]{hyperref}

\IEEEoverridecommandlockouts
\usepackage{cite}    
\usepackage{amsmath,amssymb,amsfonts,upgreek}
\usepackage{algorithmic}
\usepackage{textcomp}
\usepackage{xcolor}
\usepackage{cite}
\usepackage{url}
\usepackage{microtype}
\usepackage{amsfonts}
\usepackage{amssymb}
\usepackage{mathrsfs}
\usepackage{euscript}
\usepackage{graphicx}
\usepackage{multirow}
\usepackage{algorithm}
\usepackage{algorithmic}
\usepackage{changepage}
\usepackage{color}
\usepackage{silence}
\usepackage{caption}
\usepackage{subcaption}
\usepackage{todonotes}
\usepackage{scalerel}
\usepackage{tikz}
\usepackage{pgfplots} \usepgfplotslibrary{groupplots} \pgfplotsset{compat=1.18}
\usetikzlibrary{svg.path}
\usepackage{balance}
\usepackage{svg}
\usetikzlibrary{fit, positioning, shapes.geometric, fit, arrows.meta, calc, backgrounds}
\usepackage{pgfplots}
\pgfplotsset{compat=newest}
\definecolor{darkgreen}{rgb}{0, 0.5, 0} 
\definecolor{lightpurple}{rgb}{0.7, 0.4, 1} 
\definecolor{orcidlogocol}{HTML}{A6CE39}
\tikzset{
orcidlogo/.pic={
\fill[orcidlogocol] svg{M256,128c0,70.7-57.3,128-128,128C57.3,256,0,198.7,0,128C0,57.3,57.3,0,128,0C198.7,0,256,57.3,256,128z};
\fill[white] svg{M86.3,186.2H70.9V79.1h15.4v48.4V186.2z}
svg{M108.9,79.1h41.6c39.6,0,57,28.3,57,53.6c0,27.5-21.5,53.6-56.8,53.6h-41.8V79.1z M124.3,172.4h24.5c34.9,0,42.9-26.5,42.9-39.7c0-21.5-13.7-39.7-43.7-39.7h-23.7V172.4z}
svg{M88.7,56.8c0,5.5-4.5,10.1-10.1,10.1c-5.6,0-10.1-4.6-10.1-10.1c0-5.6,4.5-10.1,10.1-10.1C84.2,46.7,88.7,51.3,88.7,56.8z};
}
}

\newcommand\orcidicon[1]{\href{https://orcid.org/#1}{\mbox{\scalerel*{
\begin{tikzpicture}[yscale=-1,transform shape]
\pic{orcidlogo};
\end{tikzpicture}
}{|}}}}
\newtheorem{lemma}{Lemma}
\newtheorem{proposition}{Proposition}
\newtheorem{corollary}{Corollary}
\newtheorem{remark}{Remark}

\newcommand{\Exp}{\mathbb{E}}
\newcommand{\vect}[1]{\mathbf{#1}}

\DeclareMathOperator{\SINR}{SINR}

\usepackage{xcolor} 
\definecolor{cxai}{HTML}{2A78D6}
\definecolor{cwmmse}{HTML}{0D366B}
\definecolor{crzf}{HTML}{55534C}
\definecolor{cdrs}{HTML}{EB6834}
\definecolor{cs4}{HTML}{1BAF7A}
\definecolor{clstm}{HTML}{EDA100}
\definecolor{cold}{HTML}{E87BA4}
\definecolor{ceph}{HTML}{7B4FBF}
\definecolor{crvq}{HTML}{8C8C8C}
\definecolor{cgain}{HTML}{0F8B8D}
\pgfplotsset{
  every axis/.append style={font=\footnotesize, tick label style={font=\scriptsize},
    label style={font=\footnotesize}, legend style={font=\scriptsize, cells={anchor=west}},
    grid=major, grid style={gray!25}, line width=0.7pt},
}

\providecommand{\CC}{\mathbb{C}}

\providecommand{\CN}{\mathcal{CN}}
\providecommand{\tr}{\operatorname{tr}}
\providecommand{\diag}{\operatorname{diag}}
\usetikzlibrary{shapes.misc,decorations.pathreplacing,patterns,intersections}
\usepgfplotslibrary{colormaps}
\definecolor{cgs}{HTML}{2A78D6}     
\definecolor{cbb}{HTML}{1F4E8C}     
\definecolor{cte}{HTML}{C0392B}     
\definecolor{cwmmse}{HTML}{111111}  
\definecolor{crzf}{HTML}{6E6A60}    
\definecolor{cs4}{HTML}{1BAF7A}     
\definecolor{cdrs}{HTML}{EB6834}    
\definecolor{clstm}{HTML}{EDA100}   
\definecolor{cold}{HTML}{E87BA4}    
\definecolor{ceph}{HTML}{7B4FBF}    
\definecolor{crvq}{HTML}{8C8C8C}    
\definecolor{cgain}{HTML}{0F8B8D}   
\definecolor{cu1}{HTML}{1F77B4}
\definecolor{cu2}{HTML}{2CA02C}
\definecolor{cu3}{HTML}{9467BD}
\definecolor{cu4}{HTML}{D62728}
\definecolor{corb}{HTML}{7B4FBF}    
\definecolor{cfbk}{HTML}{D35400}    
\definecolor{cown}{HTML}{D62728}
\definecolor{coth}{HTML}{2CA02C}
\pgfplotsset{
  every axis/.append style={font=\footnotesize, tick label style={font=\scriptsize},
    label style={font=\footnotesize}, legend style={font=\scriptsize, cells={anchor=west}},
    grid=major, grid style={gray!25}, line width=0.7pt},
  colormap={plasma}{rgb255=(13,8,135) rgb255=(84,2,163) rgb255=(139,10,165) rgb255=(185,50,137)
    rgb255=(219,92,104) rgb255=(244,136,73) rgb255=(254,188,43) rgb255=(240,249,33)},
  colormap={feedbackgain}{rgb255(0)=(178,24,43) rgb255(1)=(239,138,98) rgb255(2)=(253,219,199)
    rgb255(3)=(247,247,247) rgb255(4)=(209,229,240) rgb255(5)=(103,169,207) rgb255(6)=(33,102,172)},
  colormap={lossmap}{rgb255(0)=(255,255,229) rgb255(1)=(254,227,145) rgb255(2)=(254,153,41)
    rgb255(3)=(217,95,14) rgb255(4)=(153,52,4)},
  colormap={cividis}{rgb255=(0,34,78) rgb255=(35,62,108) rgb255=(85,91,108) rgb255=(124,123,120)
    rgb255=(166,157,117) rgb255=(212,193,99) rgb255=(253,234,69)},
}

\begin{document}

\title{Feeding Back Only What the Orbit Cannot Predict: Ephemeris-Aided Learned CSI Feedback for LEO Satellite Downlinks}

\author{
$\text{Jalal Jalali}^{\orcidicon{0000-0002-3609-6775}}$,\ \IEEEmembership{Member, IEEE},
$\text{Mostafa Darabi}^{\orcidicon{0000-0003-4194-3307}}$,\ \IEEEmembership{Member, IEEE},
$\text{Furkan Bagci}^{\orcidicon{0009-0008-0473-5764}}$,\ \IEEEmembership{Student Member, IEEE},
         and~
$\text{Natasha Devroye
}^{\orcidicon{0000-0002-1619-4095}}$,\ \IEEEmembership{Fellow, IEEE} 
\vspace{-0.5em}         
\thanks{
Jalal Jalali and Mostafa Darabi are with the Wireless Communication Research Group, JuliaSpace LLC, Chicago, IL, USA (e-mail: \{\href{mailto:josh@juliaspace.com}{\texttt{josh}}, \href{mailto:mosi@juliaspace.com}{\texttt{mosi}}\}\texttt{@juliaspace.com})
Furkan Bagci and Natasha Devroye are or were with the Department of Electrical and Computer Engineering, University of Illinois Chicago, Chicago, IL, USA (e-mail: \{\href{mailto:fbagc@uic.edu}{\texttt{fbagc}}, \href{mailto:devroye@uic.edu}{\texttt{devroye}}\}@\texttt{uic.edu}).
{(\textit{Corresponding author: Jalal Jalali.})}
}
}

\maketitle
\bstctlcite{IEEEexample:BSTcontrol}
\begin{abstract}
Multi-user precoding from a low-Earth-orbit (LEO) satellite requires current channel state information (CSI), but the channel changes within the feedback delay of several milliseconds. We show that most of this CSI is predictable from the orbit. For a geometry-based multipath model, we prove that each channel equals the line-of-sight steering vector, known from the ephemeris and user location, times a complex gain, up to a relative residual energy below $10^{-4}$ for 16 antennas and scatterers within 200~m. Since linear precoding ignores the phase of this gain, only its magnitude, the envelope, must be reported. In the proposed ephemeris-aided, delay-aware scheme, each user sends a few learned bits, an on-board recurrent network converts the delayed reports into envelope estimates, and an unrolled weighted minimum mean-square error (WMMSE) precoder uses the ephemeris steering vectors. For a 14-GHz, 600-km, 4-user downlink, 2-bit reports every 5~ms achieve 99.2\% of the perfect-CSI WMMSE sum rate, whereas predictors fed with 1.02~Mbit/s of CSI per user remain below zero-feedback ephemeris precoding. An interpretability analysis reveals that nearly co-directional users limit the sum rate and that the proposed precoder suppresses their interference 9 to 12~dB more than a terrestrial end-to-end design retrained for LEO.
\end{abstract}


\section{Introduction}\label{sec:intro}

\IEEEPARstart{L}{ow}-Earth-orbit (LEO) satellite constellations are a key component of the non-terrestrial networks (NTN) of fifth-generation (5G) systems and beyond \cite{kodheli2021satellite,lin2021fivegspace}. Serving several terminals in one beam and one frequency band requires the satellite to precode across its array, and the precoding gain depends on the accuracy of the downlink channel state information (CSI) at the time of transmission \cite{vazquez2016precoding}. Two properties of the LEO link make this CSI difficult to obtain. First, the loop from the downlink pilots via the uplink reports to the on-board precoder spans several milliseconds. Second, the line-of-sight (LoS) Doppler shift reaches the order of 100~kHz at Ku-band, and even after the terminal pre-compensates it \cite{lin2021doppler}, the paths reflected near the user rotate relative to the LoS path at up to about 120~Hz. The channel thus changes within the feedback loop. Moreover, the NTN specifications of the 3rd Generation Partnership Project (3GPP) target frequency-division duplex (FDD) operation, in which each terminal has to report its downlink channel \cite{lin2021fivegspace}, and learned CSI feedback has been studied in 3GPP \cite{3gpp38843}.

At the same time, a LEO satellite can predict a large part of its channels in advance. Its ephemeris and the terminal positions, obtained by satellite navigation, fix the direction of every user at any future instant, since the terminals move far more slowly than the satellite. This paper asks which part of the CSI the satellite cannot predict from the orbit, how many feedback bits this part requires, and why learned feedback schemes succeed or fail in exploiting it.

\subsection{Related Work}
Many works avoid instantaneous CSI in LEO systems. You \emph{et al.} \cite{you2020massive} designed LEO massive multiple-input multiple-output (MIMO) transmission from statistical CSI, namely the user angles and the second-order channel statistics, which was extended to the downlink transmit design in \cite{li2022downlink}. Location-assisted precoding computes the beamformers from the user positions \cite{guidotti2022location}. These schemes are robust to the feedback delay but cannot track the gain fluctuations that affect the multi-user interference.

A second line of work predicts the channel to compensate for the delay. Deep learning-based predictors were developed for LEO massive MIMO in \cite{zhang2021deep} and combined with multibeam precoding in \cite{ying2024deep}. A structured state-space predictor with Doppler-regularized eigenvalues and uncertainty-triggered feedback requests was proposed in \cite{hameed2026deep}. Such predictors take a history of full CSI vectors as input, which in FDD operation requires the uplink to carry the complete channel vector at the pilot rate. Channel aging was studied for terrestrial massive MIMO in \cite{truong2013effects}. {The age of the newest CSI report at the transmitter is its age of information (AoI), and a nonlinear function of the AoI measures the staleness when the value of an update decays with its age, as the correlation of a fading channel does \cite{kaul2012real,yates2021age}.} For satellite systems, reinforcement learning has been used to map delayed CSI to precoders \cite{omid2025reinforcement,aristodemou2026multi}. Model-based feedback of polynomial delay, Doppler and phase coefficients was proposed for multi-satellite transmission in \cite{zhu2026toward}. The learned satellite schemes use the full channel, including the part that the orbit determines.

For terrestrial FDD massive MIMO, deep autoencoders let the base station recover the channel from a short learned codeword \cite{wen2018deep,10683207}. Recurrent extensions exploit the temporal correlation of the CSI \cite{wang2019deep}. Other works train the downlink pilots, the user encoder and the precoder as a single network where the loss is the negative sum rate \cite{sohrabi2021deep} or a weighted sum of the negative sum rate and the feedback rate \cite{carpi2023precoding}. This approach was extended to multi-cell systems in \cite{carpi2026learned}. These designs assume quasi-static channels and instantaneous feedback, and they use no side information at the transmitter~\cite{10556024}. Limited-feedback theory shows that the number of bits needed to quantize the channel direction grows linearly with the number of transmit antennas \cite{jindal2006mimo}.
In our previous work \cite{bucchignani2026interpretability}, we explained the operation of a terrestrial precoding-oriented feedback design through latent-space visualizations, beam patterns and received power matrices. 
In this work, we extend this analysis to LEO satellite channels and adopt the terrestrial
design, retrained under the LEO channel conditions, as a benchmark.

\subsection{Motivation and Contributions}
The learning-based satellite works above assume that the full CSI reaches the satellite, and the terrestrial designs learn what to feed back but assume no feedback delay, no orbital dynamics and no side information at the transmitter. None of these works identifies which part of the LEO multipath CSI the satellite cannot infer from the geometry, or explains how a learned scheme handles the users that the array cannot resolve. The main contributions of this paper are as follows.
\begin{itemize}
\item \emph{Structure of the LEO CSI:} For a geometry-based LEO channel with per-path orbital Doppler, we prove that all paths of a user depart within a cone of half-width $r_{\rm s}/h_{\rm sat}$, where $r_{\rm s}$ is the scatterer radius and $h_{\rm sat}$ the altitude, and we bound the error of the resulting rank-one channel. With the phase invariance of linear precoding, the rate-relevant CSI of a user thus reduces to a single envelope, for which we characterize the decorrelation. Prediction-based feedback and channel quantizers spend almost all of their bits on the known direction and on the phase.
\item \emph{Learned feedback and precoding:} Each user sends a learned $B$-bit message, a recurrent unit on board fuses the delayed messages, the ephemeris and the age of each report into an envelope estimate, and an unrolled weighted minimum mean-square error (WMMSE) algorithm in a $K\times K$ form for $K$ users computes the precoder from the ephemeris steering vectors scaled by these envelopes. All blocks are trained jointly for the sum rate at the time of use.
\item \emph{Performance and interpretability:} We compare the proposed scheme with full-CSI prediction, channel quantization, ephemeris precoding with and without envelope feedback, a fitted envelope filter, a black-box learned precoder and a terrestrial end-to-end (TE) design \cite{carpi2023precoding} retrained for LEO. We show that the sum rate depends on the direction error of the CSI rather than on its normalized mean-square error (NMSE), and that the orbit keeps this error far below that of any considered scheme that feeds back the channel vector. Received power matrices, beam patterns and the feedback messages reveal that users within one beamwidth of each other are present in almost every slot and limit the sum rate, and that the feedback mainly decides which of them is served. The proposed scheme learns to shrink stale envelopes toward their mean and to let its solver assume a signal-to-noise ratio (SNR) below the actual one, whereas TE spends its feedback on the user directions, which the orbit already provides.
\end{itemize}

\textit{Notation:} Bold lowercase and uppercase letters denote vectors and matrices. The operators $(\cdot)^{\sf T}$, $(\cdot)^{*}$, $(\cdot)^{\sf H}$, $\|\cdot\|$, $\|\cdot\|_F$, $\tr(\cdot)$ and $\Exp[\cdot]$ denote the transpose, the conjugate, the conjugate transpose, the Euclidean and Frobenius norms, the trace and the expectation. The identity matrix of size $n$ is $\vect{I}_n$, $\CN(0,\sigma^2)$ is the circularly symmetric complex Gaussian distribution, $\lfloor\cdot\rfloor$ and $\lfloor\cdot\rceil$ denote the floor and the rounding to the nearest integer, and $[x]$ refers to the 1-ms slot $x$.

\section{System Model and Design Objective}\label{sec:model}

\begin{figure*}[!t]
\centering
\begin{tikzpicture}[font=\scriptsize, >=Latex, x=0.96cm, y=0.96cm]
\begin{scope}
\clip (-0.15,0.05) rectangle (11.35,5.95);
\fill[green!10] (5.6,-30) circle (32);
\draw[green!40!black, thick] (5.6,-30) circle (32);
\draw[gray!70, dashed] (5.6,-30) circle (34.97);
\end{scope}
\node[gray!60!black, anchor=west] at (-0.1,4.33) {orbit, $h_{\rm sat}=600$~km};
\coordinate (U1) at (1.5,1.736);
\coordinate (U2) at (1.88,1.783);
\coordinate (U3) at (7.2,1.960);
\coordinate (U4) at (9.7,1.736);
\coordinate (S) at (5.6,4.97);
\coordinate (A) at (5.6,4.64);   
\foreach \u/\c in {U1/cu1,U2/cu2,U3/cu3,U4/cu4} {
  \fill[\c, opacity=0.13] (A) -- ($(\u)+(-0.42,0.02)$) -- ($(\u)+(0.42,0.02)$) -- cycle;
}
\foreach \u/\c in {U1/cu1,U2/cu2,U3/cu3,U4/cu4} \draw[\c, thick] (A) -- ($(\u)+(0,0.26)$);
\coordinate (T3) at (6.78,1.98);
\coordinate (B3) at (7.62,1.95);
\draw[cu3, densely dashed] (A) -- ($(T3)+(0,0.30)$);
\draw[cu3, densely dashed] (A) -- ($(B3)+(0,0.22)$);
\draw[cu3, ->, densely dashed] ($(T3)+(0.08,0.2)$) -- ($(U3)+(-0.12,0.2)$);
\draw[cu3, ->, densely dashed] ($(B3)+(-0.09,0.14)$) -- ($(U3)+(0.13,0.18)$);
\draw[cu3!70!black, dashed, thin] ($(U3)+(0,0.02)$) ellipse (0.58 and 0.11);
\node[cu3!70!black, anchor=north west, inner sep=1pt] at ($(U3)+(0.5,-0.06)$) {$r_{\rm s}$};
\foreach \s in {-1,1} {
  \fill[blue!55!black] ($(S)+(\s*0.33,-0.12)$) rectangle ($(S)+(\s*1.43,0.12)$);
  \foreach \i in {1,...,4} \draw[blue!25, very thin] ($(S)+(\s*0.33+\s*\i*0.22,-0.12)$) -- ++(0,0.24);
}
\draw[black!60] ($(S)+(-0.33,0)$) -- ($(S)+(-0.28,0)$) ($(S)+(0.28,0)$) -- ($(S)+(0.33,0)$);
\fill[gray!25, draw=black!70] ($(S)+(-0.28,-0.22)$) rectangle ($(S)+(0.28,0.22)$);
\foreach \i in {0,...,7} \fill[orange!85!black] ($(S)+(-0.27+\i*0.07,-0.33)$) rectangle ++(0.05,0.09);
\node[orange!60!black, anchor=east, fill=white, inner sep=1pt] at ($(S)+(-1.5,0.02)$) {ULA, $N_t$ elements};
\draw[->, red!70!black, thick] ($(S)+(-0.55,0.4)$) -- node[above=-1pt, red!70!black]{$\vect{v}_{\rm sat}$} ++(1.1,0);
\draw[gray!70!black, densely dotted, <->] ($(A)+(0,-0.08)$) -- node[fill=white, inner sep=1pt]{$h_{\rm sat}$} (5.6,2.0);
\foreach \x/\y in {1.05/1.71, 3.55/1.95, 6.78/1.98, 9.25/1.72} {
  \draw[brown!60!black, thick] (\x,\y) -- ++(0,0.13);
  \fill[green!45!black] (\x,\y+0.21) circle (0.085);
}
\foreach \x/\y in {2.40/1.815, 4.48/1.97, 7.62/1.95, 10.18/1.70} {
  \fill[orange!35!brown] (\x-0.075,\y) rectangle (\x+0.075,\y+0.12);
  \fill[red!45!brown] (\x-0.105,\y+0.12) -- (\x,\y+0.21) -- (\x+0.105,\y+0.12) -- cycle;
}
\foreach \u in {U1,U2,U3,U4} {
  \draw[black!75, thick] (\u) -- ++(0,0.12);
  \fill[black!70] ($(\u)+(-0.13,0.26)$) arc[start angle=180, end angle=360, radius=0.13] -- cycle;
}
\node[cu1, font=\scriptsize\bfseries, anchor=north east, inner sep=1pt] at ($(U1)+(0.10,-0.12)$) {User 1};
\node[cu2, font=\scriptsize\bfseries, anchor=north west, inner sep=1pt] at ($(U2)+(-0.10,-0.12)$) {User 2};
\node[cu3, font=\scriptsize\bfseries] at ($(U3)+(0,-0.3)$) {User 3};
\node[cu4, font=\scriptsize\bfseries] at ($(U4)+(0,-0.27)$) {User 4};
\node[cu1!80!black, align=left, anchor=west] at (0.15,3.05) {pilots\\$\vect{y}_k^{\sf T}=\vect{h}_k^{\sf T}\vect{X}+\vect{n}_k^{\sf T}$};
\draw[->, cfbk, thick, densely dashed] ($(U4)+(0.12,0.32)$) to[out=88, in=-20] ($(S)+(0.55,-0.36)$);
\node[cfbk, align=left, anchor=west] at (9.62,3.45) {report $\vect{b}_k$:\\$B$ bits every\\$T_{\rm fb}$, after $D$};
\node[draw=black!45, fill=white, rounded corners=2pt, align=left, anchor=south west, inner sep=2.5pt] at (-0.08,0.1)
  {$\vect{h}_k=\sum_{m=1}^{M}\alpha_{k,m}\vect{a}(u_{k,m})\approx g_k\,\textcolor{corb}{\vect{a}(\hat u_k)}$, \ $|u_{k,m}{-}u_{k,1}|\leq r_{\rm s}/h_{\rm sat}$\\[1pt]
   \textcolor{corb}{$\vect{a}(\hat u_k)$: computed from the ephemeris and the user location}\\
   \textcolor{cfbk}{$|g_k|$: the only CSI to feed back, one number per user}\quad $\angle g_k$: not needed};
\node[draw=black!45, fill=yellow!6, rounded corners=2pt, align=left, anchor=north east, inner sep=2.5pt] at (11.33,5.92)
  {\textbf{On board, every slot $t$}\\
   ephemeris $+$ location $\to\hat u_k[t{+}\Delta]$\\
   reports and age $\to$ envelopes\\
   unrolled WMMSE $\to\vect{W}[t]$};
\begin{scope}[shift={(0.0,5.62)}]
\draw[->, thick] (0,0) -- (0.6,0) node[right]{along track (array axis)};
\draw[thick] (0,-0.3) circle (0.07); \fill (0,-0.3) circle (0.022);
\node[anchor=west] at (0.08,-0.3) {cross track};
\end{scope}
\node at (5.6,-0.2) {(a)};
\end{tikzpicture}%
\hfill
\begin{tikzpicture}[font=\scriptsize, >=Latex, x=2.25mm, y=5mm]
\draw[->] (-0.5,0) -- (22.8,0) node[right]{$t$ (ms)};
\foreach \t in {0,...,22} \draw (\t,0.08) -- (\t,-0.08);
\foreach \t in {0,5,10,15,20} \node[below] at (\t,-0.1) {\t};
\foreach \t in {0,5,10,15,20} \fill[blue!70] (\t,0.15) -- ++(-0.35,0.45) -- ++(0.7,0) -- cycle;
\foreach \t in {4,9,14,19} {
  \draw[->, cfbk, thick] (\t-4,0.65) to[out=60,in=120] (\t,0.2);
  \fill[cfbk] (\t,0) circle (2.2pt);
}
\node[cfbk] at (11,2.05) {report arrives after $D=4$};
\node[blue!70!black, anchor=west] at (-0.6,-1.05) {$\blacktriangledown$ pilots and encoding every $T_{\rm fb}=5$};
\draw[green!45!black, thick, |->] (9,-2.1) -- node[below, align=center]{decided in slot $t$, used in slot $t{+}\Delta$} (13,-2.1);
\begin{scope}[yshift=-2.55cm]
\draw[->] (-0.5,0) -- (22.8,0) node[right]{$t$};
\draw[->] (-0.5,0) -- node[sloped, above]{$a[t]{-}\Delta$} (-0.5,2.0);
\draw[thick, red!70!black] (4,0.8) -- (8.9,1.78) (9,0.8) -- (13.9,1.78) (14,0.8) -- (18.9,1.78) (19,0.8) -- (22.4,1.48);
\draw[densely dotted] (-0.5,0.8) -- (22.4,0.8) node[right]{$D$};
\node at (11,-1.0) {(b)};
\end{scope}
\end{tikzpicture}
\caption{LEO multi-user downlink. (a) Geometry. Each channel consists of a LoS path and $M-1$ single-bounce paths through scatterers within $r_{\rm s}$ of the user. The users report $B$ bits every $T_{\rm fb}$ slots, and the satellite computes the direction $\hat u_k$ from the ephemeris and the user location. Users 1 and 2 share a beam, as a pair of users does in almost every slot. (b) Protocol timing for $T_{\rm fb}=5$ and $D=\Delta=4$, and age $a[t]-\Delta$ of the newest report at the time of decision.}
\label{fig:system}
\end{figure*}
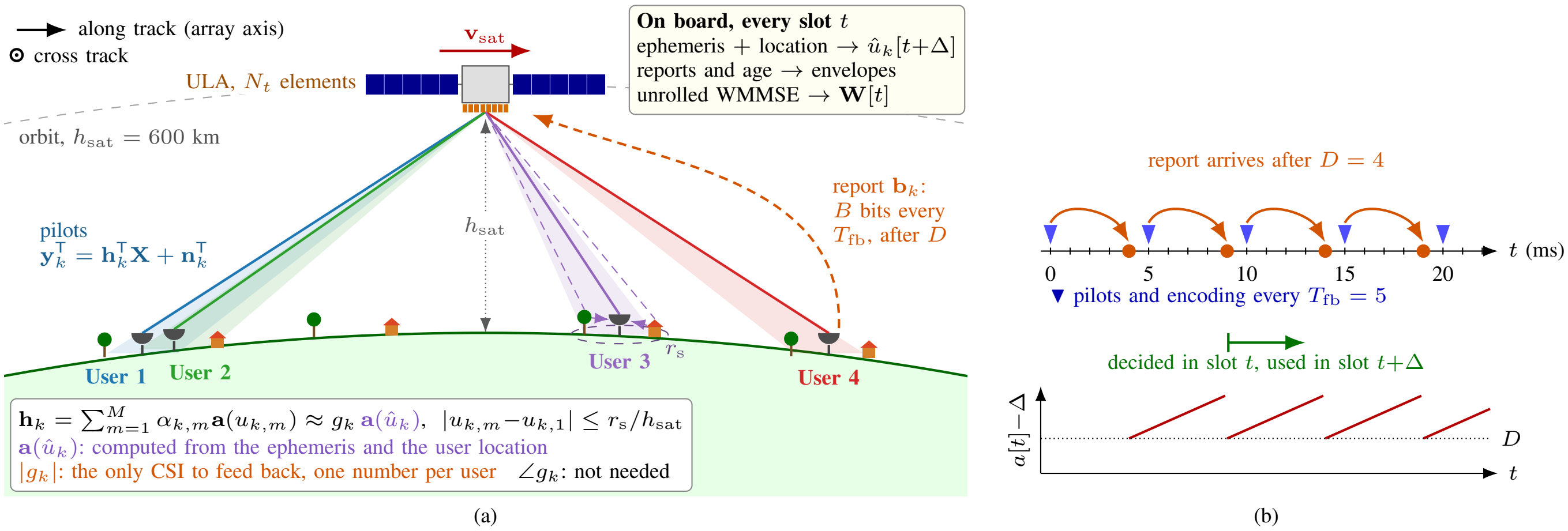

\subsection{Network Geometry}
As illustrated in Fig.~\ref{fig:system}(a), we consider the LEO scenario and the geometry-based channel model of \cite{hameed2026deep}, extended to multiple users and to a large-scale gain. A satellite on a circular orbit at altitude $h_{\rm sat}=600$~km moves with speed $v_{\rm sat}=\sqrt{\mu_{\rm E}/(R_{\rm E}+h_{\rm sat})}\approx7.56$~km/s, where $\mu_{\rm E}$ is the gravitational parameter and $R_{\rm E}$ the radius of the Earth. The satellite is directly above a reference point at $t=0$, and the simulated pass lasts 10~s. 
It carries a half-wavelength uniform linear array (ULA) of $N_t$ elements aligned with its velocity vector, with the broadside pointing at nadir.
The array response vector is:
\begin{equation}
\vect{a}(u)=\big[e^{j\pi iu}\big]_{i=-(N_t-1)/2}^{(N_t-1)/2}\in\CC^{N_t},\qquad \|\vect{a}(u)\|^2=N_t,
\label{eq:steer}
\end{equation}
where $u=\sin\theta$ is the direction cosine along the array axis, with $\theta$ the angle of departure from broadside. The $K$ users, each with a single antenna, are dropped uniformly in a disk of radius 200~km around the reference point and are fixed on the ground, and the rotation of the Earth is neglected.

\subsection{Channel Model With Per-Path Orbital Doppler}
The channel of user $k$ at time $t$ is the sum of $M$ paths, given by
\begin{equation}
\vect{h}_k(t)=\sum_{m=1}^{M}\alpha_{k,m}(t)\,\vect{a}\big(u_{k,m}(t)\big),
\label{eq:channel}
\end{equation}
where $m=1$ is the LoS path and $m=2,\dots,M$ are single-bounce paths through ground scatterers at a distance $r_{k,m}\in[r_{\min},r_{\rm s}]$ from the user. The complex path gains are
\begin{equation}
\alpha_{k,m}(t)=\sqrt{\beta_k(t)P_m}\,e^{j(\phi_{k,m}+2\pi\int_0^t f_{{\rm D},k,m}(t')\,dt')},
\label{eq:gain}
\end{equation}
where the phases $\phi_{k,m}$ are independent and uniformly distributed in $[0,2\pi)$, the power split for the Rician factor $\kappa$ is $P_1=\kappa/(\kappa+1)$ and $P_m=1/((\kappa+1)(M-1))$ for $m\geq2$, and $\beta_k(t)$ is the large-scale gain, i.e., the free-space path gain of the LoS leg, normalized to its value at 600~km, times a log-normal shadowing term. The Doppler shift of each path is determined by the projection of the satellite velocity onto the unit vector $\vect{d}_{k,m}(t)$ in the departure direction of the path, i.e.,
\begin{equation}
f_{{\rm D},k,m}(t)=\frac{f_c}{c}\,\vect{v}_{\rm sat}(t)^{\sf T}\vect{d}_{k,m}(t),
\label{eq:doppler}
\end{equation}
where $f_c$ is the carrier frequency and $c$ is the speed of light. Hence, unlike in block-fading or Gauss--Markov models, the time variation of the channel follows from the geometry. {Section~\ref{sec:res_channels} repeats the sum-rate comparison with 3GPP NTN and shadowed-Rician fading.}

As assumed for NTN terminals \cite{lin2021fivegspace,3gpp38821}, each user computes the Doppler shift of its LoS path from its global navigation satellite system (GNSS) position and the broadcast ephemeris and removes it from the received signal. This multiplies $\vect{h}_k$ by a user-specific phase and leaves the differential Doppler $\nu_{k,m}=f_{{\rm D},k,m}-f_{{\rm D},k,1}$ on the scattered paths. The distance and the azimuth of each scatterer are uniformly distributed in $[r_{\min},r_{\rm s}]$ and $[0,2\pi)$, and the default parameters are listed in Table~\ref{tab:params}. The excess delay of a scattered path is at most $2r_{\rm s}/c\approx1.3~\mu$s, and we assume a narrowband channel that is constant within a slot. The LoS Doppler compensation is ideal, the feedback link is error-free, and the sum rate does not account for the pilot and feedback overhead. Unlike in \cite{carpi2023precoding}, the feedback overhead is fixed by the number of bits per report.

\subsection{Pilot Transmission, Feedback and Timing}
Time is slotted at 1~ms, and we give durations such as $T_{\rm fb}$, $D$ and $\Delta$ interchangeably in slots and in milliseconds. In each slot, the satellite can transmit $L$ pilot symbols $\vect{X}\in\CC^{N_t\times L}$ with unit power per column, and user $k$ observes
\begin{equation}
\vect{y}_k[n]^{\sf T}=\vect{h}_k[n]^{\sf T}\vect{X}+\vect{n}_k[n]^{\sf T},\qquad \vect{n}_k[n]\sim\CN(\vect{0},\sigma^2\vect{I}_L),
\label{eq:pilots}
\end{equation}
where the pilot noise has the same variance $\sigma^2$ as the data noise. We use $L=N_t$ orthogonal discrete Fourier transform (DFT) pilots. Unlike in \cite{carpi2023precoding} and in our previous work \cite{bucchignani2026interpretability}, the pilots are not learned, which gives all schemes except TE the same observations. In the slots $n\in\{0,T_{\rm fb},2T_{\rm fb},\dots\}$, all users map their observations to feedback messages $\vect{b}_k[n]\in\{0,1\}^B$, which reach the satellite in slot $n+D$. The delay $D$ covers the one-way propagation time, which is 2.0 to 2.2~ms at 600~km, and the processing time. The precoder computed in slot $t$ is applied to the data that the users receive in slot $t+\Delta$, where $\Delta$ covers the processing time and the one-way downlink propagation time. For $t\geq D$, the newest report available in slot $t$ was measured in slot $\lfloor(t-D)/T_{\rm fb}\rfloor T_{\rm fb}$, and its age at the time of use is
\begin{equation}
a[t]=t+\Delta-T_{\rm fb}\Big\lfloor\frac{t-D}{T_{\rm fb}}\Big\rfloor\in[D+\Delta,\,D+\Delta+T_{\rm fb}-1].
\label{eq:age}
\end{equation}
With the default values $T_{\rm fb}=5$, $D=4$ and $\Delta=4$, which are illustrated in Fig.~\ref{fig:system}(b), the reports are 8 to 12~ms old when they are used.

\subsection{Data Transmission and Sum-Rate Objective}
For the data received in slot $t+\Delta$, the satellite transmits $\vect{W}[t]\vect{s}$, where $\vect{W}[t]=[\vect{w}_1[t],\dots,\vect{w}_K[t]]\in\CC^{N_t\times K}$ is the precoding matrix computed in slot $t$ with $\tr(\vect{W}\vect{W}^{\sf H})\leq P$, and $\vect{s}$ contains the data symbols with $\Exp[\vect{s}\vect{s}^{\sf H}]=\vect{I}_K$. User $k$ then observes $y_k=\vect{h}_k^{\sf T}\vect{W}\vect{s}+n_k$, where $n_k\sim\CN(0,\sigma^2)$ is the receiver noise, and attains the signal-to-interference-plus-noise ratio (SINR)
\begin{equation}
\SINR_k(\vect{H},\vect{W})=\frac{|\vect{h}_k^{\sf T}\vect{w}_k|^2}{\sum_{j\neq k}|\vect{h}_k^{\sf T}\vect{w}_j|^2+\sigma^2},
\label{eq:sinr}
\end{equation}
where $\vect{H}=[\vect{h}_1,\dots,\vect{h}_K]^{\sf T}$. Since $\beta_k$ is normalized to the free-space path gain at 600~km, $P/\sigma^2$ is the SNR of a single antenna with power $P$ at this reference range without shadowing. We refer to it as the transmit SNR and set $P=1$. The sum rate is $R(\vect{H},\vect{W})=\sum_{k=1}^K\log_2(1+\SINR_k(\vect{H},\vect{W}))$. We aim to design the user feedback mappings $\mathcal{F}_k$ and the satellite mapping $\mathcal{G}$ that maximize the long-term average sum rate, i.e.,
\begin{subequations}\label{eq:problem}
\begin{align}
\max_{\{\mathcal{F}_k\},\,\mathcal{G}}\ \ & \Exp\Big[\frac{1}{|\mathcal{T}|}\sum_{t\in\mathcal{T}}R\big(\vect{H}[t+\Delta],\vect{W}[t]\big)\Big]\\
\text{s.t.}\ \ & \vect{b}_k[n]=\mathcal{F}_k(\vect{y}_k[n])\in\{0,1\}^B,\ \forall k,\\
& \vect{W}[t]=\mathcal{G}\big(\{\vect{b}_k[n]\}_{n+D\leq t},\{\boldsymbol{\chi}_k[t']\}_{t'\leq t+\Delta}\big),\\
& \tr(\vect{W}[t]\vect{W}[t]^{\sf H})\leq P,
\end{align}
\end{subequations}
where $\mathcal{T}$ is the set of decision slots and $\boldsymbol{\chi}_k[t]$ is the side information described below, which enters up to slot $t+\Delta$, since the ephemeris and the user locations are known in advance. Problem \eqref{eq:problem} is challenging because the feedback is causal, delayed and limited to $B$ bits per report, and the precoder must anticipate the channel at the time of use.

As side information, the satellite knows its ephemeris and a coarse location of each user, which fixed users can report at a negligible rate. We assume a location error with a standard deviation of 100~m per axis, i.e., $1.7\times10^{-4}$~rad at 600~km. From this information, the satellite computes, at no feedback cost, the nominal departure direction $\hat{\vect{d}}_k[t]$ in its body frame and the nominal one-way delay $\hat\tau_k[t]$, which form $\boldsymbol{\chi}_k[t]=(\hat{\vect{d}}_k[t],\hat\tau_k[t])$, and $\hat u_k[t]$ denotes the component of $\hat{\vect{d}}_k[t]$ along the array axis.

\section{Structure of the LEO Multipath CSI}\label{sec:analysis}

In this section, we show that the satellite knows the direction of each channel from its orbit (Lemma~\ref{lem:collapse} and Remark~\ref{rem:loc}), that the users then need to report only its envelope (Remark~\ref{rem:phase} and Corollary~\ref{cor:dimension}), and how much of the envelope survives the feedback delay (Proposition~\ref{prop:envelope} and Remark~\ref{rem:slow}). Since the scatterers lie within $r_{\rm s}$ of the user and the satellite is at altitude $h_{\rm sat}$, all paths of a user depart within $\delta=r_{\rm s}/h_{\rm sat}$ of the LoS direction, and the following lemma bounds the channel energy outside this direction.

\begin{lemma}[Angular collapse]\label{lem:collapse}
Let $\delta=r_{\rm s}/h_{\rm sat}$ and $\epsilon(x)=\pi^2x^2(N_t^2-1)/12$. For every user and path, $|u_{k,m}(t)-u_{k,1}(t)|\leq\delta$ holds. With $g_k(t)=\vect{a}(u_{k,1})^{\sf H}\vect{h}_k(t)/N_t$ and $\vect{e}_k=\vect{h}_k-g_k\vect{a}(u_{k,1})$, we have
\begin{equation}
\frac{\|\vect{e}_k(t)\|^2}{N_t\beta_k(t)}\leq\frac{(M-1)\,\epsilon(\delta)}{\kappa+1}.
\label{eq:collapse}
\end{equation}
\end{lemma}
\begin{IEEEproof}
See Appendix~\ref{app:collapse}.
\end{IEEEproof}

For $r_{\rm s}=200$~m, $h_{\rm sat}=600$~km, $N_t=16$, $M=4$ and $\kappa=10$~dB, we have $\delta=3.3\times10^{-4}$, and the right-hand side of \eqref{eq:collapse} equals $6.4\times10^{-6}$. Hence, all paths of a user lie well inside one beam, with half-power width in $u$ is about $1.77/N_t=0.11$. 
This rank-one structure was assumed in the statistical-CSI designs of \cite{you2020massive,li2022downlink}, whereas Lemma~\ref{lem:collapse} derives it from the proximity of the scatterers to the user and bounds its error. The satellite, however, knows only an estimate $\hat u_k$ of the LoS direction $u_{k,1}$, which it computes from its ephemeris and the reported user location. The following remark accounts for the resulting error.

\begin{remark}[Location error]\label{rem:loc}
Let $|\hat u_k-u_{k,1}|\leq\delta_{\rm loc}$ and $\bar g_k=\vect{a}(\hat u_k)^{\sf H}\vect{h}_k/N_t$. The steps of Appendix~\ref{app:collapse}, applied to all $M$ paths with $|u_{k,m}-\hat u_k|\leq\delta+\delta_{\rm loc}$, yield
\begin{equation}
\frac{\|\vect{h}_k-\bar g_k\vect{a}(\hat u_k)\|}{\sqrt{N_t\beta_k}}\leq\sqrt{\frac{\kappa\,\epsilon(\delta_{\rm loc})}{\kappa+1}}+\sqrt{\frac{(M-1)\,\epsilon(\delta+\delta_{\rm loc})}{\kappa+1}}.
\label{eq:collapse_loc}
\end{equation}
For $\delta_{\rm loc}=2\times10^{-4}$, which slightly exceeds the standard deviation caused by the location error of 100~m, the square of the right-hand side equals $4.6\times10^{-5}$.
\end{remark}

Consequently, each channel can be written as $\vect{h}_k(t)\approx\bar g_k(t)\vect{a}(\hat u_k(t))$, i.e., as the product of a steering vector that the satellite can compute and a scalar that it cannot. Since $\bar g_k\approx g_k$, we write $g_k$ for both in the following. The next remark shows that only the magnitude of this scalar matters.

\begin{remark}[Phase invariance]\label{rem:phase}
For any diagonal matrix $\vect{\Phi}=\diag(e^{j\vartheta_1},\dots,e^{j\vartheta_K})$ and any $\vect{W}$, $\SINR_k(\vect{\Phi}\vect{H},\vect{W})=\SINR_k(\vect{H},\vect{W})$ holds for all $k$, since each term of \eqref{eq:sinr} depends on $\vect{h}_k$ only through $|\vect{h}_k^{\sf T}\vect{w}_j|$. Consequently, if $\vect{h}_k=g_k\vect{a}(\hat u_k)$, then $R(\vect{H},\vect{W})=R\big(\diag(|g_1|,\dots,|g_K|)\hat{\vect{A}},\vect{W}\big)$ with $\hat{\vect{A}}=[\vect{a}(\hat u_1),\dots,\vect{a}(\hat u_K)]^{\sf T}$, and the optimal precoder depends on the CSI only through $(\hat u_k,|g_k|)_{k=1}^K$.
\end{remark}

Remark~\ref{rem:phase} explains why the LoS Doppler pre-compensation, which rotates each channel by a common phase, causes no loss. It also shows that the residual phase of $g_k$, which carries the fast rotation due to the differential Doppler, is irrelevant. Together with Lemma~\ref{lem:collapse}, it determines how much CSI the users must feed back.

\begin{corollary}[Feedback dimension]\label{cor:dimension}
If $\vect{h}_k=g_k\vect{a}(\hat u_k)$ for all $k$, the sum rate of any linear precoder depends on the CSI only through the directions $\hat u_k$, which the satellite computes, and through $|g_k|$, i.e., through one nonnegative real number per user, independently of $N_t$.
\end{corollary}
Hence, a feedback scheme that describes the $N_t$-dimensional channel, either in full for prediction or by quantizing its direction \cite{jindal2006mimo}, spends almost all of its bits on the direction, which the satellite already knows, and on the phase, which no linear precoder can exploit. Zero-forcing on the ephemeris directions without any feedback should thus perform about as well as zero-forcing with perfect CSI, since its beam directions depend on $\hat{\vect{A}}$ alone, and the remaining gap to the perfect-CSI optimum stems from the unknown envelopes. Whether a delayed report of $|g_k|$ is still useful depends on how quickly the envelope changes. Its power fluctuates at the differences between the Doppler shifts of the paths, which the geometry bounds.

\begin{proposition}[Envelope dynamics]\label{prop:envelope}
The differential Doppler satisfies $|\nu_{k,m}(t)|\leq\nu_{\max}=f_cv_{\rm sat}r_{\rm s}/(c\,h_{\rm sat})$. Let $M\geq2$, and assume that the differential Doppler shifts, the path directions and $\beta_k$ are constant over a time window and that the phases $\phi_{k,m}$ are independent and uniformly distributed. Then, the normalized autocovariance of the envelope power $\rho_k(t)=|g_k(t)|^2/\beta_k$ is
\begin{equation}
C_k(\tau)=\frac{\sum_{m<m'}\tilde P_m\tilde P_{m'}\cos\big(2\pi(\nu_{k,m}-\nu_{k,m'})\tau\big)}{\sum_{m<m'}\tilde P_m\tilde P_{m'}},
\label{eq:envcorr}
\end{equation}
where $\tilde P_m=\varrho_m^2P_m$ with $1\geq\varrho_m\geq1-\epsilon(\delta)/2$ defined in Appendix~\ref{app:collapse}. Its variance $\mathrm{Var}[\rho_k]=2\sum_{m<m'}\tilde P_m\tilde P_{m'}$ deviates from $\big(2\kappa+\tfrac{M-2}{M-1}\big)/(\kappa+1)^2$ by a relative error of at most $2\epsilon(\delta)$.
\end{proposition}
\begin{IEEEproof}
See Appendix~\ref{app:envelope}.
\end{IEEEproof}

At $f_c=14$~GHz and $r_{\rm s}=200$~m, we obtain $\nu_{\max}=118$~Hz, and $C_k(\tau)$ can drop to zero within $1/(4\nu_{\max})\approx2.1$~ms. In the simulated channels, \eqref{eq:envcorr} matches the empirical autocovariance, which halves after about 4~ms, i.e., well within the report age. For $\kappa=10$~dB and $M=4$, the standard deviation of the envelope power equals 41\% of its mean, which is large enough to affect the power allocation and the interference management. The following remark therefore examines which part of the envelope a delayed report can still convey.

\begin{remark}[What survives the feedback delay]\label{rem:slow}
The envelope power $|g_k|^2=\beta_k\rho_k$ consists of a slow factor and a fast factor. The large-scale gain $\beta_k$ changes over seconds and is only partly given by the ephemeris, since the shadowing depends on the surroundings of the terminal. The small-scale factor $\rho_k$ decorrelates within a few milliseconds by Proposition~\ref{prop:envelope}. When the report age exceeds the coherence time of $\rho_k$, as it does at LEO round-trip delays, a report can only convey $\beta_k$ and the conditional statistics of $\rho_k$. A few bits per user should then suffice, and a stale estimate of $\rho_k$ must be shrunk toward its mean instead of being used as it is. 
The sawtooth $a[t]-\Delta$ in Fig.~\ref{fig:system}(b) is thus the age of information of the CSI \cite{yates2021age}, with value decays according to \eqref{eq:envcorr}.
\end{remark}

\section{Proposed Ephemeris-Aided, Delay-Aware Learned Feedback and Precoding}\label{sec:design}

\begin{figure*}[!t]
\centering
\resizebox{\textwidth}{!}{\begin{tikzpicture}[
  font=\footnotesize, >=Latex, scale=0.86, transform shape,
  blk/.style={draw, rounded corners=2pt, minimum height=8.5mm, align=center, fill=#1, inner sep=3pt},
  blk/.default=white,
  lab/.style={font=\footnotesize, align=center},
  arr/.style={->, thick}]

\node[blk=blue!15, minimum width=21mm] (enc) {Encoder $f_{\boldsymbol\theta}$\\[-1pt]{\footnotesize MLP $2L{\to}128{\to}64{\to}d$}};
\node[blk=blue!15, right=5mm of enc, minimum width=15mm] (qnt) {$b$-bit\\ quantizer $\mathcal{Q}$};
\node[blk=blue!8, above=5mm of enc, minimum width=17mm] (pil) {Pilot observation $\mathbf{y}_k[n]\in\mathbb{C}^{L}$};
\begin{scope}[on background layer]
\node[draw=blue!60, dashed, rounded corners, fit=(pil)(enc)(qnt), inner sep=3.5mm, label={[blue!60!black,font=\footnotesize\bfseries]above:User $k$ (shared weights, every $T_{\rm fb}$)}] (ue) {};
\end{scope}
\node[blk=orange!15, right=10mm of qnt, minimum width=20mm] (fb) {Feedback link\\ $B=db$ bits\\ delay $D$};
\node[blk=green!10, right=20mm of fb, minimum width=24mm] (gru) {GRU per user, weights $\boldsymbol\phi$\\ state $\boldsymbol{\xi}_k[t]\in\mathbb{R}^{128}$};
\node[blk=green!18, right=8mm of gru, minimum width=30mm, align=left] (pre) {\textbf{Precoder head}, weights $\boldsymbol\psi$\\ {\footnotesize BB: MLPs $\to\mathbf{W}$}\\ {\footnotesize GS: $\hat\gamma_k\to$ unrolled WMMSE on $\hat{\mathbf{H}}[t]$}};
\node[blk=gray!12, below=7mm of gru, minimum width=24mm] (eph) {Ephemeris + coarse location\\ $\boldsymbol{\chi}_k[t]=(\hat{\mathbf{d}}_k[t],\hat\tau_k[t])$};
\node[blk=gray!12, above=5mm of gru, minimum width=24mm] (age) {Age $a[t]-\Delta$, arrival flag $\mu_k[t]$};
\node[right=4mm of pre, align=center] (W) {$\mathbf{W}[t]$\\ {\footnotesize for slot $t{+}\Delta$}};
\begin{scope}[on background layer]
\node[draw=green!50!black, dashed, rounded corners, fit=(gru)(pre)(eph)(age), inner sep=3mm, label={[green!40!black,font=\footnotesize\bfseries]above:LEO satellite (every slot $t$)}] {};
\end{scope}
\draw[arr] (pil) -- (enc);
\draw[arr] (enc) -- node[lab,above]{$\mathbf{z}_k$} (qnt);
\draw[arr] (qnt) -- node[lab,above,pos=0.68]{$\mathbf{q}_k$} (fb);
\draw[arr] (fb) -- node[lab,above,pos=0.33]{$\mathbf{q}_k[t{-}D]$} (gru);
\draw[arr] (gru) -- node[lab,above]{$\{\boldsymbol{\xi}_k\}$} (pre);
\draw[arr] (pre) -- (W);
\draw[arr] (eph) -- (gru);
\draw[arr, densely dashed] (eph.east) -| node[lab, pos=0.25, below]{$\hat u_k[t{+}\Delta]$ (GS)} (pre.south);
\draw[arr] (age) -- (gru);
\draw[arr, densely dashed, red!70!black] (W.south) |- ++(0,-2.1) -| node[lab, pos=0.25, below]{training only: $-\frac{1}{|\mathcal{T}|}\sum_t R\big(\mathbf{H}[t{+}\Delta],\mathbf{W}[t]\big)$, gradients pass $\mathcal{Q}$ by straight-through} (enc.south);
\end{tikzpicture}}
\caption{Proposed learned feedback and precoding scheme. Each user encodes its pilot observation into $d$ latent variables of $b$ bits each. A per-user GRU on board fuses the delayed messages, the ephemeris features and the report age, and the precoder head maps all user states to the precoder for slot $t+\Delta$.}
\label{fig:arch}
\end{figure*}
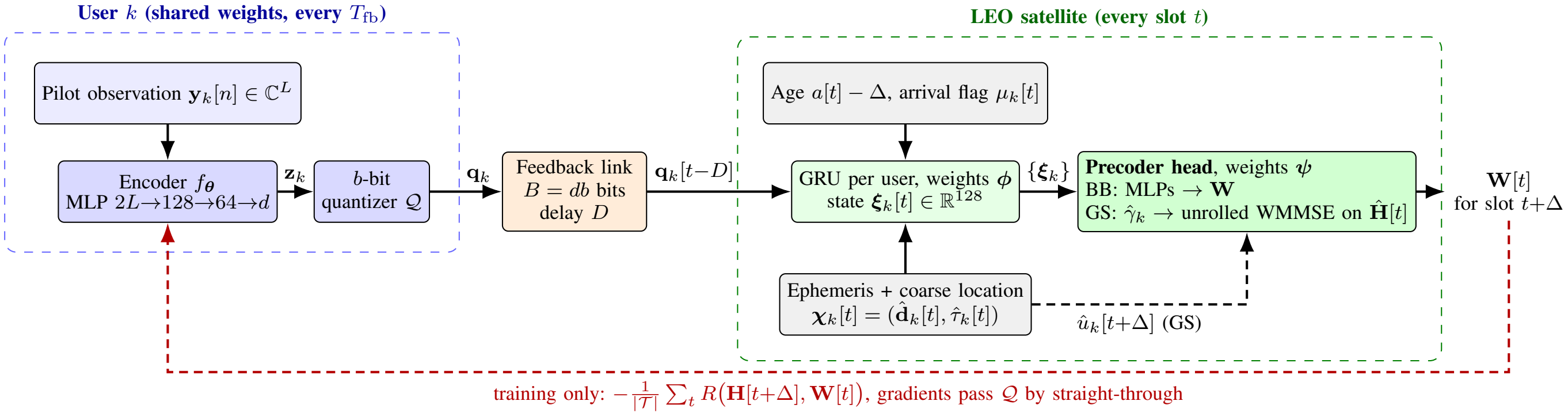

Fig.~\ref{fig:arch} shows the architecture of the proposed scheme, which implements the mappings $\mathcal{F}_k$ and $\mathcal{G}$ of \eqref{eq:problem}. The user-side encoder and the satellite-side recurrent fusion are shared by two precoder heads, namely a black-box (BB) head and the proposed geometry-structured (GS) head, which builds on the results of Section~\ref{sec:analysis}.

\subsection{User-Side Encoder and Quantizer}
User $k$ stacks the real and imaginary parts of $\vect{y}_k[n]$ and applies a multilayer perceptron (MLP) $f_{\boldsymbol\theta}$ with layer sizes $2L\to128\to64\to d$, rectified linear unit (ReLU) activations and a $\tanh$ output, which yields the latent vector $\vect{z}_k[n]\in(-1,1)^d$. The weights are shared by all users. Each latent variable is quantized by the uniform $b$-bit quantizer
\begin{equation}
\mathcal{Q}(z)=\frac{2}{2^b-1}\Big\lfloor\frac{(z+1)(2^b-1)}{2}\Big\rceil-1,
\label{eq:quant}
\end{equation}
and the $d$ quantization indices form the $B$-bit message with $B=db$. Unless stated otherwise, we use $d=8$ and $b=2$, i.e., $B=16$. No channel estimate is formed at the user. Since the MLP is trained through the quantizer, it learns what to convey, and a uniform quantizer suffices.

\subsection{Satellite-Side Recurrent Fusion}
The satellite runs one gated recurrent unit (GRU) \cite{cho2014learning} per user with shared weights and a 128-dimensional state $\boldsymbol{\xi}_k[t]$. The input of the GRU in slot $t$ is
\begin{equation}
\vect{x}_k[t]=\big[\mu_k[t]\vect{q}_k[t-D]^{\sf T},\hat{\vect{d}}_k[t]^{\sf T},\hat\tau_k[t],(a[t]-\Delta)/\tau_0,\mu_k[t]\big]^{\sf T},
\label{eq:gruin}
\end{equation}
where $\vect{q}_k[t-D]$ is the dequantized message that arrives in slot $t$, $\mu_k[t]\in\{0,1\}$ indicates an arrival, $a[t]-\Delta\in[D,D+T_{\rm fb}-1]$ is the time elapsed since the newest report was measured, which is common to all users, and $\tau_0=10$~ms is a normalization constant. The state is updated in every slot, including the slots without an arrival. The recurrence lets the satellite average the slowly varying part of the envelope over past reports (Remark~\ref{rem:slow}), and a GRU has fewer parameters than a long short-term memory unit \cite{hochreiter1997long}.

\subsection{Black-Box Precoder Head}
The BB head computes the precoder for slot $t+\Delta$ from all user states. A context MLP with layer sizes $129\to128\to128$ maps each $[\boldsymbol{\xi}_k^{\sf T},\Delta/\tau_0]^{\sf T}$ to a 128-dimensional vector, and these vectors are averaged over the users to obtain $\bar{\vect{c}}$. A shared MLP with layer sizes $257\to256\to256\to2N_t$ then maps $[\boldsymbol{\xi}_k^{\sf T},\Delta/\tau_0,\bar{\vect{c}}^{\sf T}]^{\sf T}$ to the real and imaginary parts of $\tilde{\vect{w}}_k$, and $\vect{W}=\sqrt{P}\tilde{\vect{W}}/\|\tilde{\vect{W}}\|_F$ leaves the power allocation among the users to the network. This permutation-equivariant head extends terrestrial precoding-oriented designs \cite{sohrabi2021deep,carpi2023precoding} and has to learn the entire mapping from the user states to an $N_t\times K$ matrix.

\subsection{Geometry-Structured Precoder Head}\label{sec:gs}
Section~\ref{sec:analysis} shows that the precoder only needs $(\hat u_k,|g_k|)_{k=1}^K$ and that $\hat u_k$ is available at no cost. The GS head therefore learns only the quantity that the satellite cannot compute, namely an envelope estimate for the slot of use, given by
\begin{equation}
\hat\gamma_k[t]=\exp\big(\mathrm{MLP}_{\boldsymbol\psi}([\boldsymbol{\xi}_k[t]^{\sf T},\Delta/\tau_0]^{\sf T})\big),
\label{eq:gamma}
\end{equation}
where the MLP has layer sizes $129\to64\to1$ with a ReLU activation. The structured channel estimate is $\hat{\vect{H}}[t]=\diag(\hat\gamma_1[t],\dots,\hat\gamma_K[t])\hat{\vect{A}}[t+\Delta]$ with $\hat{\vect{A}}[t]=[\vect{a}(\hat u_1[t]),\dots,\vect{a}(\hat u_K[t])]^{\sf T}$, where the directions are propagated to the slot of use with the ephemeris. The precoder is obtained by $I$ unrolled WMMSE iterations \cite{shi2011iteratively} on $\hat{\vect{H}}$, following the deep-unfolding principle \cite{hu2021iterative}, with a regularized zero-forcing (RZF) initialization. Let $\hat{\vect{h}}_k^{\sf T}$ denote the $k$th row of $\hat{\vect{H}}$. In each iteration, the receive coefficients, the mean-square-error weights and the precoder are updated as
\begin{align}
\zeta_k&=\frac{\hat{\vect{h}}_k^{\sf T}\vect{w}_k}{\sum_{j}|\hat{\vect{h}}_k^{\sf T}\vect{w}_j|^2+\sigma^2},\qquad \omega_k=\frac{1}{1-\zeta_k^{*}\hat{\vect{h}}_k^{\sf T}\vect{w}_k},\label{eq:wmmse_u}\\
\vect{W}&=\hat{\vect{H}}^{\sf H}\big(\vect{D}_\eta\hat{\vect{H}}\hat{\vect{H}}^{\sf H}+\lambda\vect{I}_K\big)^{-1}\diag(\omega_1\zeta_1,\dots,\omega_K\zeta_K),\label{eq:wmmse_w}
\end{align}
where $\vect{D}_\eta=\diag(\eta_1,\dots,\eta_K)$ with $\eta_k=\omega_k|\zeta_k|^2$, and $\lambda=\sigma^2\sum_k\eta_k/P$ is a closed-form regularizer that replaces the bisection search of \cite{shi2011iteratively}. Each update is followed by a scaling of $\vect{W}$ to full power, and in our simulations, the sum rate never decreased from one iteration to the next. By the push-through identity, \eqref{eq:wmmse_w} equals the conventional WMMSE precoder $(\hat{\vect{H}}^{\sf H}\vect{D}_\eta\hat{\vect{H}}+\lambda\vect{I}_{N_t})^{-1}\hat{\vect{H}}^{\sf H}\diag(\omega_1\zeta_1,\dots,\omega_K\zeta_K)$, and each iteration therefore solves a $K\times K$ linear system instead of an $N_t\times N_t$ one. Since all steps are differentiable, the encoder, the GRU and the envelope MLP are trained through the WMMSE iterations. As the GRU observes the age of each report, it can learn to shrink a stale envelope toward its mean (Remark~\ref{rem:slow}). Moreover, scaling $\hat{\vect{H}}$ by a common factor $\ell$ is equivalent to running \eqref{eq:wmmse_u} and \eqref{eq:wmmse_w} with the noise variance $\sigma^2/\ell^2$. The estimate $\hat\gamma_k$ therefore need not match $|g_k|$ in scale, and the training can also adapt the SNR that the solver assumes. We use $I=10$ iterations for training and $I=50$ for testing.

\subsection{Training and Complexity}
All parameters $(\boldsymbol\theta,\boldsymbol\phi,\boldsymbol\psi)$, i.e., the weights of the encoder, the GRU and the precoder head, are trained by minimizing the negative sum rate $R(\vect{H}[t+\Delta],\vect{W}[t])$, averaged over the slots $t\geq T_{\rm w}$ of mini-batches $\mathcal{B}$ of episodes of $T=64$ slots, where the first $T_{\rm w}=16$ slots serve as warm-up.
Each episode draws new users, scatterers, phases, shadowing and a random start time in the pass, and the feedback is delivered with the exact delays of \eqref{eq:age}. The gradients pass through the quantizer by the straight-through estimator \cite{bengio2013estimating}. We use Adam \cite{kingma2015adam} with an initial learning rate of $10^{-3}$, which is halved after 20 epochs without improvement, and clip the gradients at norm 5. The BB system is trained for 150 epochs of 100 steps, each with 32 new episodes, and the model with the highest sum rate on a fixed validation set is retained. The GS system is initialized with the trained encoder and GRU and fine-tuned for 60 epochs with a constant learning rate of $5\times10^{-4}$ and $I=10$. The GS variants with $B\in\{2,4,8,32\}$ use $d=B/2$ and $b=2$, the 1-bit variant uses $d=b=1$, and they follow the same 60-epoch schedule from a random initialization. 
For $B=1$, the best of three runs on the validation set is kept. For other SNRs and values of $K$ and $N_t$, BB and GS are fine-tuned from the default models for 20 to 60 epochs, and the tensors with changed dimensions are trained from scratch.

The message costs $B/T_{\rm fb}$~bit/ms per user, i.e., 3.2~kbit/s in the default setting. The GS system has 76{,}681 trainable parameters, of which the user encoder has 13{,}000, and its envelope MLP with 8{,}385 parameters replaces the 173{,}216 parameters of the BB head. Each WMMSE iteration requires $\mathcal{O}(K^2N_t+K^3)$ operations instead of $\mathcal{O}(N_t^3+KN_t^2)$ for the conventional form, and the on-board complexity per slot grows linearly with $N_t$. 

\section{Benchmark Schemes}\label{sec:baselines}

All schemes use the same test episodes, timing and transmit power, and all schemes except TE, which learns its own pilots, also use the same pilots and noise realizations. A scheme that produces a channel estimate $\hat{\vect{H}}$ is combined either with RZF \cite{peel2005vector}, i.e., $\vect{W}\propto\hat{\vect{H}}^{\sf H}(\hat{\vect{H}}\hat{\vect{H}}^{\sf H}+K\sigma^2\vect{I}_K/P)^{-1}$ normalized to $\tr(\vect{W}\vect{W}^{\sf H})=P$, or with the 50 WMMSE iterations of the GS head.
\begin{itemize}
\item \textit{Perfect CSI:} RZF and WMMSE \cite{shi2011iteratively} with the true channel $\vect{H}[t+\Delta]$. WMMSE with perfect CSI serves as a near-optimal sum-rate reference.
\item \textit{Outdated CSI:} the least-squares (LS) estimate $\hat{\vect{h}}_k=\vect{X}^{*}\vect{y}_k$ from the newest report, unquantized, with the same $T_{\rm fb}$ and $D$ as the proposed scheme.
\item \textit{CSI prediction:} a neural predictor takes the 50 most recent LS estimates, one per millisecond, and predicts the channel $D+\Delta=8$~ms ahead. We consider a structured state-space (S4) predictor \cite{gu2022efficiently} and a long short-term memory (LSTM) predictor \cite{hochreiter1997long}. The third predictor, Doppler-regularized S4 (DR-S4) \cite{hameed2026deep}, regularizes its eigenvalues by the satellite-induced Doppler. All three add a rate-aware term to the prediction loss, have 77{,}000 to 94{,}000 parameters per user and are trained for each $N_t$ at the default SNR, and S4 is also retrained for each SNR. Reporting one LS estimate per millisecond with 32 bits per real coefficient costs 1.02~Mbit/s per user, which is an upper bound for this pipeline, since feedback requests triggered by the predictive uncertainty can reduce it.
\item \textit{Channel quantization:} each user quantizes the direction of its LS estimate by random vector quantization (RVQ) with a codebook of $2^B$ random unit vectors \cite{jindal2006mimo}, $B\leq16$, or by scalar quantization (SQ) with $B/(2N_t)$ bits per real component, $B\in\{32,64,128,256\}$. The norm is reported without quantization, which favors these benchmarks.
\item \textit{Ephemeris steering:} no feedback is used, and $\hat{\vect{h}}_k=\ell\,\vect{a}(\hat u_k[t+\Delta])$ with a common level $\ell$, which is irrelevant for zero-forcing but not for WMMSE. We use $\ell=1$ and, for WMMSE, also the level that maximizes the sum rate on a separate set of 128 episodes.
\item \textit{Ephemeris with envelope feedback:} the estimate $\hat{\vect{h}}_k=|\hat g_k|\vect{a}(\hat u_k[t+\Delta])$ is combined with WMMSE, where $|\hat g_k|$ is the true envelope at the time of use (genie), the envelope of the newest LS report or the latter quantized by a uniform 3-bit quantizer of $20\log_{10}|\hat g_k|$ on $[-12,6]$~dB.
\item \textit{Fitted envelope filter:} following Remark~\ref{rem:slow}, the envelope at the time of use is estimated by an affine function of the envelope of the newest report and the mean envelope of all earlier reports of the user. Its coefficients, fitted for each report age by least squares on the separate set, weight the earlier reports by about 0.6 and the newest one by about 0.2. The estimate is combined with WMMSE, with $\ell=1$ or with a common level selected on the separate set.
\item \textit{Terrestrial end-to-end design (TE):} a precoding-oriented design \cite{carpi2023precoding}, with its internal operation analyzed in \cite{bucchignani2026interpretability}. 
Besides the pilots, TE trains a per-user MLP encoder and an on-board MLP decoder with batch-normalized ReLU layers. We replace its entropy bottleneck by the quantizer \eqref{eq:quant} with $d=8$ and $b=2$, which yields 16-bit messages as in the proposed scheme. TE has 3{,}656{,}840 parameters, is memoryless and does not use the ephemeris. In each slot, it applies the precoder decoded from the newest delivered reports. It is trained from scratch on the LEO channel with the same timing and loss for 150 epochs, with a restart of the learning-rate schedule after 80 epochs, fine-tuned for 25 epochs for other SNRs and retrained from scratch for 80 epochs for other values of $K$ and $N_t$. Its variant TE with ephemeris also feeds $\vect{a}(\hat u_k[t+\Delta])$, $\hat{\vect{d}}_k[t+\Delta]$ and $\hat\tau_k[t+\Delta]$ of all users and the report age $(a[t]-\Delta)/\tau_0$ to its decoder and is trained in the same way.
\end{itemize}
\section{Simulation Results}\label{sec:results}

\begin{table}[!t]
\centering
\caption{Simulation Parameters}
\label{tab:params}
\footnotesize
\begin{tabular}{ll}
\hline
\textbf{Parameter} & \textbf{Value (range in the sweeps)} \\
\hline
Carrier frequency $f_c$ & 14 GHz \\
Satellite altitude $h_{\rm sat}$ & 600 km \\
Array geometry & Along-track half-wavelength ULA \\
Number of antennas $N_t$ & 16 (8 to 128) \\
Number of users $K$ & 4 (2 to 8) \\
User region & disk with a radius of 200 km \\
Number of paths $M$ & 4 (1 LoS and 3 scattered) \\
Rician factor $\kappa$ & 10 dB (0 to 14 dB) \\
Scatterer distance & 20 to $r_{\rm s}=200$ m ($r_{\rm s}$ up to 10 km) \\
Shadowing standard deviation & 2 dB \\
Transmit SNR $P/\sigma^2$ & 10 dB (0 to 20 dB) \\
Pilot length $L$ & $N_t$ (DFT pilots) \\
Feedback bits $B=db$ & $16=8\times2$ (1 to 256) \\
Reporting period $T_{\rm fb}$ & 5 ms \\
Delay $D$ and lead time $\Delta$ & 4 ms each \\
Report age at the time of use & 8 to 12 ms (0 to 20 ms) \\
Location error standard deviation & 100 m per axis (up to 20 km) \\
WMMSE iterations $I$ & 10 (training), 50 (test) \\
Test set & 256 episodes of 48 slots of 1 ms \\
\hline
\end{tabular}
\end{table}

All schemes are evaluated on the same 256 test episodes of 48 slots with the parameters of Table~\ref{tab:params}. 
We therefore also report the paired difference between GS and each scheme, and its 95\% confidence interval over the episodes is much narrower than the confidence intervals of the individual sum rates.

\subsection{Sum Rate in the Default Setting}\label{sec:res_default}

\begin{table}[!t]
\centering
\caption{Sum Rate and Paired Difference to the Proposed Scheme in the Default Setting, With Levels $\ell$ Selected on a Separate Set}
\label{tab:default}
\footnotesize
\setlength{\tabcolsep}{2.2pt}
\begin{tabular}{lccc}
\hline
\textbf{Scheme} & \textbf{Feedback} & \textbf{Sum rate} & \textbf{GS minus} \\
 & \textbf{per user} & \textbf{(bit/s/Hz)} & \textbf{scheme} \\
\hline
\multicolumn{4}{l}{\textit{Perfect CSI and genie envelope}} \\
WMMSE, perfect CSI & -- & 16.59 & $-0.15\pm0.04$ \\
RZF, perfect CSI & -- & 13.36 & $3.08\pm0.25$ \\
WMMSE, ephem.\ and genie $|g_k|$ & -- & 16.59 & $-0.15\pm0.04$ \\
\hline
\multicolumn{4}{l}{\textit{Learned feedback and precoding ($B=16$ unless stated)}} \\
GS (proposed) & 3.2 kbit/s & 16.44 & -- \\
GS, $B=2$ & 0.4 kbit/s & 16.46 & $-0.03\pm0.03$ \\
GS, $B=1$ & 0.2 kbit/s & 16.40 & $0.03\pm0.04$ \\
GS, trained without feedback & 0 & 16.30 & $0.14\pm0.06$ \\
TE & 3.2 kbit/s & 15.36 & $1.08\pm0.12$ \\
TE with ephemeris & 3.2 kbit/s & 15.36 & $1.08\pm0.12$ \\
BB & 3.2 kbit/s & 15.17 & $1.27\pm0.16$ \\
\hline
\multicolumn{4}{l}{\textit{Ephemeris steering (WMMSE unless stated)}} \\
No feedback, RZF & 0 & 13.49 & $2.95\pm0.30$ \\
No feedback & 0 & 16.25 & $0.19\pm0.07$ \\
No feedback, level $\ell=0.6$ & 0 & 16.29 & $0.15\pm0.05$ \\
Newest envelope & 6.4 kbit/s & 16.39 & $0.05\pm0.04$ \\
Fitted envelope filter & 6.4 kbit/s & 16.43 & $0.00\pm0.04$ \\
Fitted filter, level $\ell=0.8$ & 6.4 kbit/s & 16.50 & $-0.06\pm0.03$ \\
Fitted filter, 3 bits, $\ell=0.8$ & 0.6 kbit/s & 16.49 & $-0.05\pm0.03$ \\
\hline
\multicolumn{4}{l}{\textit{Feedback of the channel vector}} \\
S4 prediction, WMMSE & 1.02 Mbit/s & 16.04 & $0.40\pm0.04$ \\
LSTM prediction, WMMSE & 1.02 Mbit/s & 15.99 & $0.45\pm0.04$ \\
DR-S4 prediction, WMMSE & 1.02 Mbit/s & 15.61 & $0.83\pm0.06$ \\
S4 prediction, RZF & 1.02 Mbit/s & 12.81 & $3.63\pm0.28$ \\
Outdated CSI, WMMSE & 205 kbit/s & 11.86 & $4.58\pm0.14$ \\
Outdated CSI, RZF & 205 kbit/s & 9.99 & $6.45\pm0.25$ \\
SQ, $B=256$, RZF & 51 kbit/s & 9.99 & $6.45\pm0.25$ \\
RVQ, $B=16$, RZF & 3.2 kbit/s & 6.20 & $10.24\pm0.16$ \\
\hline
\end{tabular}
\end{table}

Table~\ref{tab:default} compares all schemes in the default setting, where the feedback loads of RVQ and SQ exclude the unquantized norm. Four observations stand out.

\emph{The ephemeris outweighs 1.02~Mbit/s of CSI feedback.} Without any feedback, RZF on the ephemeris steering vectors slightly exceeds RZF with perfect CSI, and WMMSE on the same vectors comes within 0.34~bit/s/Hz of the perfect-CSI optimum. The three predictors, which receive the full channel every millisecond, remain below this zero-feedback benchmark with WMMSE, and S4 also with RZF. RVQ and SQ fare even worse, since they spend their bits on a direction that the satellite already knows (Corollary~\ref{cor:dimension}).

\emph{The envelope is the only missing CSI.} WMMSE on the ephemeris steering vectors with the genie envelope matches the perfect-CSI sum rate, as Corollary~\ref{cor:dimension} predicts. The gap between zero-feedback ephemeris WMMSE and this genie is thus all that envelope feedback can gain. A report of the newest envelope recovers less than half of this gap, since the envelope has largely decorrelated when it is used.

\emph{A few learned bits recover about half of this gap.} GS achieves 99.1\% of the perfect-CSI WMMSE sum rate with 16-bit reports, and 2-bit reports perform as well. Trained without feedback, GS only matches ephemeris WMMSE with a tuned level, and the feedback contributes the rest. A fitted envelope filter matches GS and slightly exceeds it with a tuned level, also with 3-bit reports. Section~\ref{sec:res_envelope} shows that GS has learned similar operations.

\emph{The structure, not the size of the network, carries the gain.} TE and BB also use 16-bit messages but fall more than 1~bit/s/Hz below GS and even below zero-feedback ephemeris WMMSE. TE has 48 times as many parameters as GS, and BB has the same encoder and GRU architecture. Feeding the ephemeris to the TE decoder leaves its sum rate unchanged. Their deficit thus appears to lie in the mapping from the reports to an $N_t\times K$ precoding matrix, which Sections~\ref{sec:res_power} and~\ref{sec:res_select} examine.

\subsection{Direction Error and Age of the CSI}\label{sec:res_direction}

\begin{figure*}[!t]
\centering
\input{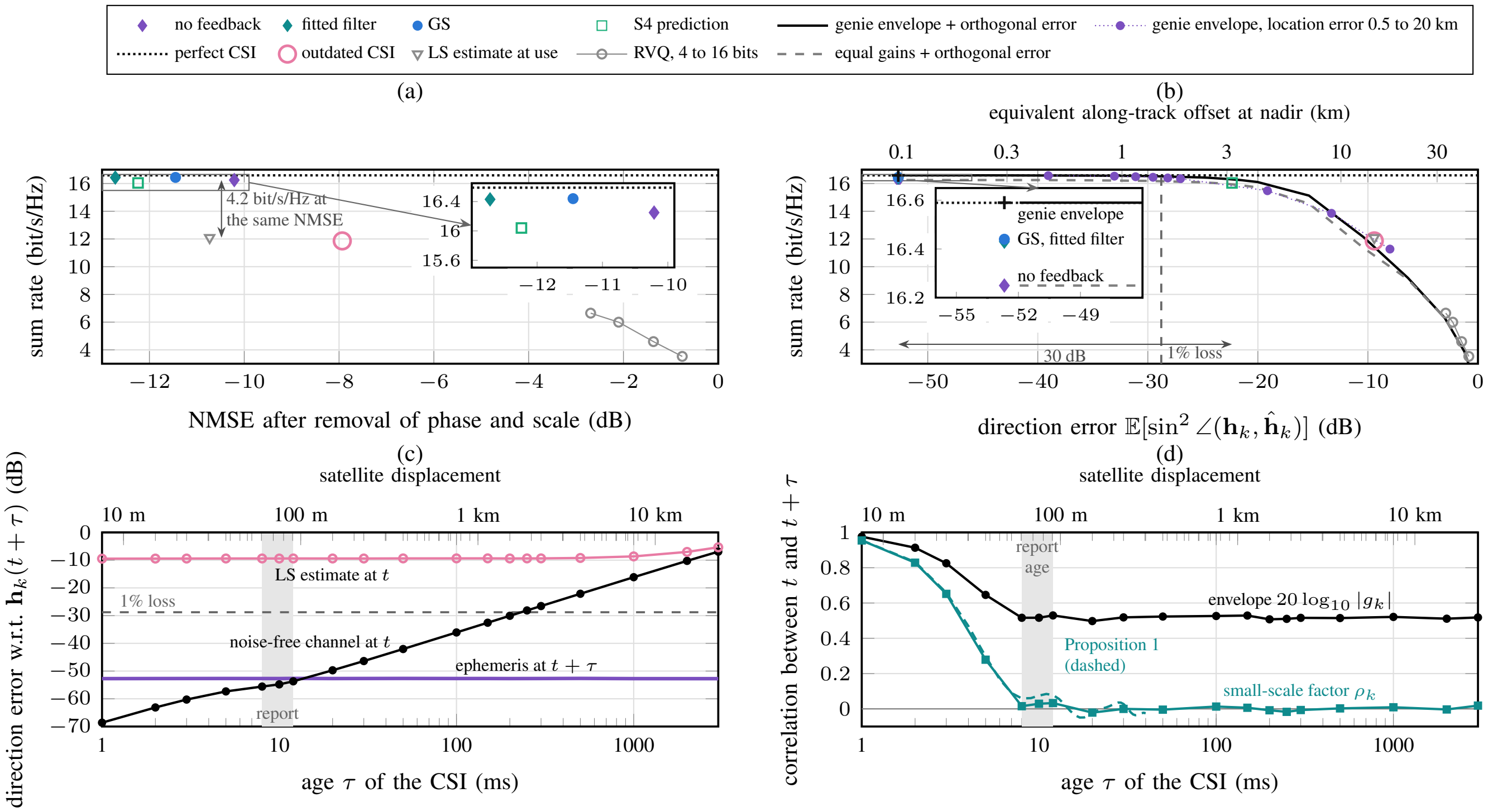}
\caption{Sum rate of 50 WMMSE iterations {for the main schemes of Table~\ref{tab:default}} versus (a) their NMSE after removing the phase of each user and a common real scale and (b) their direction error $\Exp[\sin^2\angle(\vect{h}_k,\hat{\vect{h}}_k)]$, with $\ell=1$ except for GS. Filled markers use the ephemeris steering vectors and open markers the channel vector, the genie envelope lies outside (a), and TE and BB form no channel estimate. In (b), the curves add isotropic errors orthogonal to $\vect{a}(\hat u_k)$ to the ephemeris steering vectors with the genie envelope or with equal gains. (c) Direction error of three estimates with respect to $\vect{h}_k(t+\tau)$. (d) Correlation of the envelope and of $\rho_k$ between $t$ and $t+\tau$. In (b) and (c), the dashed lines mark a 1\% loss due to location errors and the shaded bands the report ages.}
\label{fig:direction}
\end{figure*}

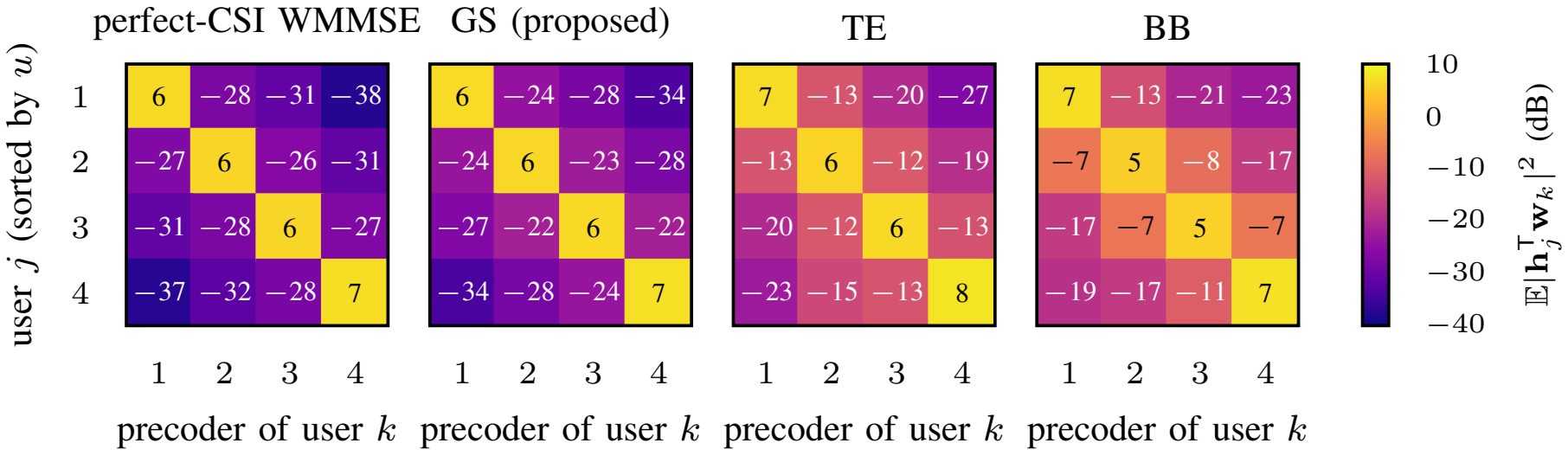
\begin{figure*}[!t]
\centering
\begin{tikzpicture}
\begin{groupplot}[group style={group size=4 by 1, horizontal sep=3.2mm, vertical sep=6mm,
    yticklabels at=edge left},
  scale only axis, width=2.0cm, height=2.0cm, enlargelimits=false, axis on top, grid=none,
  y dir=reverse, colormap name=plasma, point meta min=-40, point meta max=10,
  tick align=outside, tick style={draw=none}, title style={yshift=-1.0ex, font=\footnotesize}]
\nextgroupplot[xtick={1,...,4}, ytick={1,...,4}, title={perfect-CSI WMMSE}, ylabel={user $j$ (sorted by $u$)}, xlabel={precoder of user $k$}]
\addplot[matrix plot*, mesh/cols=4, point meta=explicit] table[meta index=2] {
1 1 6.3
2 1 -27.7
3 1 -31.1
4 1 -37.5
1 2 -27.0
2 2 5.8
3 2 -26.3
4 2 -31.1
1 3 -31.2
2 3 -27.7
3 3 5.9
4 3 -27.1
1 4 -37.2
2 4 -31.7
3 4 -28.0
4 4 6.8
};
\node[font=\fontsize{6}{7}\selectfont, text=black] at (axis cs:1,1) {6};
\node[font=\fontsize{6}{7}\selectfont, text=white] at (axis cs:2,1) {$-$28};
\node[font=\fontsize{6}{7}\selectfont, text=white] at (axis cs:3,1) {$-$31};
\node[font=\fontsize{6}{7}\selectfont, text=white] at (axis cs:4,1) {$-$38};
\node[font=\fontsize{6}{7}\selectfont, text=white] at (axis cs:1,2) {$-$27};
\node[font=\fontsize{6}{7}\selectfont, text=black] at (axis cs:2,2) {6};
\node[font=\fontsize{6}{7}\selectfont, text=white] at (axis cs:3,2) {$-$26};
\node[font=\fontsize{6}{7}\selectfont, text=white] at (axis cs:4,2) {$-$31};
\node[font=\fontsize{6}{7}\selectfont, text=white] at (axis cs:1,3) {$-$31};
\node[font=\fontsize{6}{7}\selectfont, text=white] at (axis cs:2,3) {$-$28};
\node[font=\fontsize{6}{7}\selectfont, text=black] at (axis cs:3,3) {6};
\node[font=\fontsize{6}{7}\selectfont, text=white] at (axis cs:4,3) {$-$27};
\node[font=\fontsize{6}{7}\selectfont, text=white] at (axis cs:1,4) {$-$37};
\node[font=\fontsize{6}{7}\selectfont, text=white] at (axis cs:2,4) {$-$32};
\node[font=\fontsize{6}{7}\selectfont, text=white] at (axis cs:3,4) {$-$28};
\node[font=\fontsize{6}{7}\selectfont, text=black] at (axis cs:4,4) {7};
\nextgroupplot[xtick={1,...,4}, ytick={1,...,4}, title={GS (proposed)}, xlabel={precoder of user $k$}]
\addplot[matrix plot*, mesh/cols=4, point meta=explicit] table[meta index=2] {
1 1 6.5
2 1 -24.3
3 1 -28.0
4 1 -33.5
1 2 -23.8
2 2 6.0
3 2 -22.7
4 2 -27.9
1 3 -26.9
2 3 -22.0
3 3 6.2
4 3 -22.0
1 4 -33.8
2 4 -28.3
3 4 -23.9
4 4 7.0
};
\node[font=\fontsize{6}{7}\selectfont, text=black] at (axis cs:1,1) {6};
\node[font=\fontsize{6}{7}\selectfont, text=white] at (axis cs:2,1) {$-$24};
\node[font=\fontsize{6}{7}\selectfont, text=white] at (axis cs:3,1) {$-$28};
\node[font=\fontsize{6}{7}\selectfont, text=white] at (axis cs:4,1) {$-$34};
\node[font=\fontsize{6}{7}\selectfont, text=white] at (axis cs:1,2) {$-$24};
\node[font=\fontsize{6}{7}\selectfont, text=black] at (axis cs:2,2) {6};
\node[font=\fontsize{6}{7}\selectfont, text=white] at (axis cs:3,2) {$-$23};
\node[font=\fontsize{6}{7}\selectfont, text=white] at (axis cs:4,2) {$-$28};
\node[font=\fontsize{6}{7}\selectfont, text=white] at (axis cs:1,3) {$-$27};
\node[font=\fontsize{6}{7}\selectfont, text=white] at (axis cs:2,3) {$-$22};
\node[font=\fontsize{6}{7}\selectfont, text=black] at (axis cs:3,3) {6};
\node[font=\fontsize{6}{7}\selectfont, text=white] at (axis cs:4,3) {$-$22};
\node[font=\fontsize{6}{7}\selectfont, text=white] at (axis cs:1,4) {$-$34};
\node[font=\fontsize{6}{7}\selectfont, text=white] at (axis cs:2,4) {$-$28};
\node[font=\fontsize{6}{7}\selectfont, text=white] at (axis cs:3,4) {$-$24};
\node[font=\fontsize{6}{7}\selectfont, text=black] at (axis cs:4,4) {7};
\nextgroupplot[xtick={1,...,4}, ytick={1,...,4}, title={TE}, xlabel={precoder of user $k$}]
\addplot[matrix plot*, mesh/cols=4, point meta=explicit] table[meta index=2] {
1 1 6.6
2 1 -12.6
3 1 -19.6
4 1 -27.0
1 2 -12.8
2 2 5.6
3 2 -11.8
4 2 -19.1
1 3 -20.2
2 3 -12.3
3 3 6.2
4 3 -13.1
1 4 -22.9
2 4 -14.8
3 4 -12.8
4 4 7.5
};
\node[font=\fontsize{6}{7}\selectfont, text=black] at (axis cs:1,1) {7};
\node[font=\fontsize{6}{7}\selectfont, text=white] at (axis cs:2,1) {$-$13};
\node[font=\fontsize{6}{7}\selectfont, text=white] at (axis cs:3,1) {$-$20};
\node[font=\fontsize{6}{7}\selectfont, text=white] at (axis cs:4,1) {$-$27};
\node[font=\fontsize{6}{7}\selectfont, text=white] at (axis cs:1,2) {$-$13};
\node[font=\fontsize{6}{7}\selectfont, text=black] at (axis cs:2,2) {6};
\node[font=\fontsize{6}{7}\selectfont, text=white] at (axis cs:3,2) {$-$12};
\node[font=\fontsize{6}{7}\selectfont, text=white] at (axis cs:4,2) {$-$19};
\node[font=\fontsize{6}{7}\selectfont, text=white] at (axis cs:1,3) {$-$20};
\node[font=\fontsize{6}{7}\selectfont, text=white] at (axis cs:2,3) {$-$12};
\node[font=\fontsize{6}{7}\selectfont, text=black] at (axis cs:3,3) {6};
\node[font=\fontsize{6}{7}\selectfont, text=white] at (axis cs:4,3) {$-$13};
\node[font=\fontsize{6}{7}\selectfont, text=white] at (axis cs:1,4) {$-$23};
\node[font=\fontsize{6}{7}\selectfont, text=white] at (axis cs:2,4) {$-$15};
\node[font=\fontsize{6}{7}\selectfont, text=white] at (axis cs:3,4) {$-$13};
\node[font=\fontsize{6}{7}\selectfont, text=black] at (axis cs:4,4) {8};
\nextgroupplot[xtick={1,...,4}, ytick={1,...,4}, title={BB}, xlabel={precoder of user $k$}, colorbar, colorbar style={y dir=normal, width=2mm, ytick={-40,-30,-20,-10,0,10}, yticklabel style={font=\fontsize{6}{7}\selectfont}, ylabel={$\Exp|\vect{h}_j^{\sf T}\vect{w}_k|^2$ (dB)}, ylabel style={font=\scriptsize}}]
\addplot[matrix plot*, mesh/cols=4, point meta=explicit] table[meta index=2] {
1 1 6.8
2 1 -13.5
3 1 -20.7
4 1 -23.3
1 2 -7.0
2 2 4.9
3 2 -8.4
4 2 -16.6
1 3 -17.1
2 3 -7.2
3 3 5.3
4 3 -6.9
1 4 -18.7
2 4 -17.1
3 4 -11.1
4 4 7.2
};
\node[font=\fontsize{6}{7}\selectfont, text=black] at (axis cs:1,1) {7};
\node[font=\fontsize{6}{7}\selectfont, text=white] at (axis cs:2,1) {$-$13};
\node[font=\fontsize{6}{7}\selectfont, text=white] at (axis cs:3,1) {$-$21};
\node[font=\fontsize{6}{7}\selectfont, text=white] at (axis cs:4,1) {$-$23};
\node[font=\fontsize{6}{7}\selectfont, text=black] at (axis cs:1,2) {$-$7};
\node[font=\fontsize{6}{7}\selectfont, text=black] at (axis cs:2,2) {5};
\node[font=\fontsize{6}{7}\selectfont, text=white] at (axis cs:3,2) {$-$8};
\node[font=\fontsize{6}{7}\selectfont, text=white] at (axis cs:4,2) {$-$17};
\node[font=\fontsize{6}{7}\selectfont, text=white] at (axis cs:1,3) {$-$17};
\node[font=\fontsize{6}{7}\selectfont, text=black] at (axis cs:2,3) {$-$7};
\node[font=\fontsize{6}{7}\selectfont, text=black] at (axis cs:3,3) {5};
\node[font=\fontsize{6}{7}\selectfont, text=black] at (axis cs:4,3) {$-$7};
\node[font=\fontsize{6}{7}\selectfont, text=white] at (axis cs:1,4) {$-$19};
\node[font=\fontsize{6}{7}\selectfont, text=white] at (axis cs:2,4) {$-$17};
\node[font=\fontsize{6}{7}\selectfont, text=white] at (axis cs:3,4) {$-$11};
\node[font=\fontsize{6}{7}\selectfont, text=black] at (axis cs:4,4) {7};
\end{groupplot}
\end{tikzpicture}
\caption{Received power matrices for $K=4$. Entry $(j,k)$ is the average power $\Exp|\vect{h}_j^{\sf T}\vect{w}_k|^2$ that user $j$ receives from the precoder of user $k$ over the slots in which both users are served, i.e., achieve at least 0.05~bit/s/Hz, with the users sorted by $u$. The noise power is $-10$~dB.}
\label{fig:power}
\end{figure*}

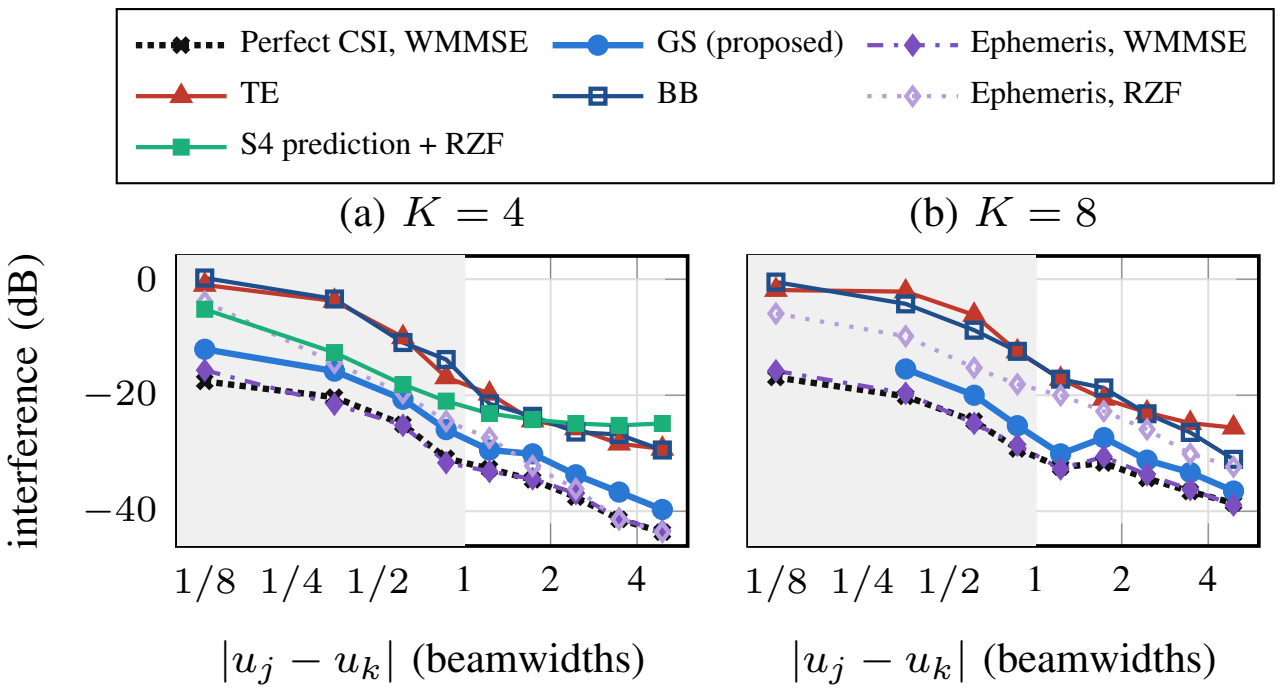
\begin{figure}[!t]
\centering
\begin{tikzpicture}
\begin{groupplot}[group style={group size=2 by 1, horizontal sep=4mm, yticklabels at=edge left},
  width=0.56\columnwidth, height=3.5cm, xmode=log, xmin=0.1, xmax=6, ymin=-46, ymax=4,
  xtick={0.125,0.25,0.5,1,2,4}, xticklabels={$1/8$,$1/4$,$1/2$,1,2,4},
  xlabel={$|u_j-u_k|$ (beamwidths)}, title style={yshift=-1.2ex}]
\nextgroupplot[title={(a) $K=4$}, ylabel={interference (dB)}, legend to name=leg:leak, legend columns=3, legend style={font=\fontsize{6}{7}\selectfont, /tikz/every even column/.append style={column sep=2pt}}]
\fill[gray!12] (axis cs:0.1,-46) rectangle (axis cs:1,4);
\addplot[cwmmse, very thick, densely dotted, mark=x, mark size=1.8pt, mark options={solid}] coordinates {(0.125,-17.62) (0.3536,-20.35) (0.6124,-25.04) (0.866,-30.88) (1.225,-32.68) (1.732,-34.59) (2.449,-37.57) (3.464,-41.4) (4.899,-43.61)}; \addlegendentry{Perfect CSI, WMMSE}
\addplot[cgs, very thick, mark=*, mark size=1.4pt, mark options={solid}] coordinates {(0.125,-12.08) (0.3536,-15.85) (0.6124,-20.7) (0.866,-25.93) (1.225,-29.46) (1.732,-30.11) (2.449,-33.72) (3.464,-36.7) (4.899,-39.71)}; \addlegendentry{GS (proposed)}
\addplot[ceph, thick, dashdotted, mark=diamond*, mark size=1.6pt, mark options={solid}] coordinates {(0.125,-15.69) (0.3536,-21.56) (0.6124,-25.19) (0.866,-31.64) (1.225,-33.15) (1.732,-34.42) (2.449,-36.95) (3.464,-41.32) (4.899,-43.4)}; \addlegendentry{Ephemeris, WMMSE}
\addplot[cte, thick, mark=triangle*, mark size=1.8pt, mark options={solid}] coordinates {(0.125,-0.99) (0.3536,-3.762) (0.6124,-10.02) (0.866,-16.92) (1.225,-19.75) (1.732,-24.37) (2.449,-25.73) (3.464,-28.36) (4.899,-29.25)}; \addlegendentry{TE}
\addplot[cbb, thick, mark=square, mark size=1.4pt, mark options={solid}] coordinates {(0.125,0.2065) (0.3536,-3.417) (0.6124,-10.92) (0.866,-13.85) (1.225,-21.49) (1.732,-23.64) (2.449,-26.36) (3.464,-26.79) (4.899,-29.45)}; \addlegendentry{BB}
\addplot[ceph!55, thick, dotted, mark=diamond, mark size=1.6pt, mark options={solid}] coordinates {(0.125,-3.882) (0.3536,-14.44) (0.6124,-19.68) (0.866,-24.49) (1.225,-27.38) (1.732,-32.18) (2.449,-36.14) (3.464,-41.42) (4.899,-43.61)}; \addlegendentry{Ephemeris, RZF}
\addplot[cs4, thick, mark=square*, mark size=1.2pt, mark options={solid}] coordinates {(0.125,-5.189) (0.3536,-12.65) (0.6124,-18.16) (0.866,-21.02) (1.225,-23.16) (1.732,-24.21) (2.449,-24.88) (3.464,-25.2) (4.899,-24.88)}; \addlegendentry{S4 prediction + RZF}
\nextgroupplot[title={(b) $K=8$}]
\fill[gray!12] (axis cs:0.1,-46) rectangle (axis cs:1,4);
\addplot[cwmmse, very thick, densely dotted, mark=x, mark size=1.8pt, mark options={solid}, forget plot] coordinates {(0.125,-16.94) (0.3536,-20.19) (0.6124,-24.47) (0.866,-29.26) (1.225,-32.41) (1.732,-31.7) (2.449,-34.35) (3.464,-36.61) (4.899,-38.62)};
\addplot[cgs, very thick, mark=*, mark size=1.4pt, mark options={solid}, forget plot] coordinates {(0.3536,-15.48) (0.6124,-20.01) (0.866,-25.26) (1.225,-30.12) (1.732,-27.32) (2.449,-31.2) (3.464,-33.32) (4.899,-36.53)};
\addplot[ceph, thick, dashdotted, mark=diamond*, mark size=1.6pt, mark options={solid}, forget plot] coordinates {(0.125,-15.8) (0.3536,-19.67) (0.6124,-24.86) (0.866,-28.58) (1.225,-32.71) (1.732,-30.6) (2.449,-33.69) (3.464,-36.26) (4.899,-38.93)};
\addplot[cte, thick, mark=triangle*, mark size=1.8pt, mark options={solid}, forget plot] coordinates {(0.125,-1.865) (0.3536,-2.144) (0.6124,-6.168) (0.866,-12.47) (1.225,-17.22) (1.732,-20.63) (2.449,-22.99) (3.464,-24.82) (4.899,-25.59)};
\addplot[cbb, thick, mark=square, mark size=1.4pt, mark options={solid}, forget plot] coordinates {(0.125,-0.5005) (0.3536,-4.252) (0.6124,-8.793) (0.866,-12.44) (1.225,-17.24) (1.732,-18.75) (2.449,-23.2) (3.464,-26.42) (4.899,-31.06)};
\addplot[ceph!55, thick, dotted, mark=diamond, mark size=1.6pt, mark options={solid}, forget plot] coordinates {(0.125,-5.931) (0.3536,-9.834) (0.6124,-15.27) (0.866,-18.11) (1.225,-20.02) (1.732,-22.77) (2.449,-25.89) (3.464,-30.12) (4.899,-32.34)};
\end{groupplot}
\node[anchor=south] at ($(group c1r1.north)!0.5!(group c2r1.north)+(-1.5mm,3.5mm)$) {\pgfplotslegendfromname{leg:leak}};
\end{tikzpicture}
\caption{Average interference power $\Exp|\vect{h}_j^{\sf T}\vect{w}_k|^2$ between two served users versus their separation $|u_j-u_k|$ in units of the half-power beamwidth $1.77/N_t$ for (a) $K=4$ and (b) $K=8$ (80-epoch TE, without S4 prediction). The shaded region marks separations below one beamwidth.}
\vspace{-5mm}
\label{fig:leak}
\end{figure}

Fig.~\ref{fig:direction} explains why the ephemeris outweighs the CSI feedback. The NMSE fails to rank the schemes, since it weighs an error along the channel, which only misstates the power of a user, as much as an error orthogonal to the channel, which steers the nulls of the other beams away from this user. The predictors therefore achieve a lower NMSE than the ephemeris but a lower sum rate. The direction error instead aligns all estimates, including those with location errors of up to 20~km, with the two reference curves of Fig.~\ref{fig:direction}(b). 
The direction thus determines the sum rate, and the envelope, with a value equal to the gap between the two curves, changes it by less than 1~bit/s/Hz. 
The ephemeris lies far to the left of the point at which location errors cost 1\% of the sum rate, whereas all pilot-based estimates of the channel vector lie to its right, with direction errors that correspond to along-track offsets of several kilometers. GS therefore takes the directions from the orbit and uses its feedback only for the envelopes.

Fig.~\ref{fig:direction}(c) and (d) show that the direction and the envelope age on different time scales. Over the report age of 8 to 12~ms, the satellite moves by less than 100~m, and an outdated noise-free channel would still point more accurately than the ephemeris. The LS estimate is limited by pilot noise rather than by its age, and the predictors average out only part of this noise. The envelope behaves in the opposite way. Its small-scale factor $\rho_k$ decorrelates within the report age, as Proposition~\ref{prop:envelope} predicts, whereas the large-scale gain keeps the correlation of the envelope at about 0.5. A report thus conveys only the slowly varying part of the envelope, which explains why a few bits suffice.

\subsection{Interference Among Co-Directional Users}\label{sec:res_power}

Two users frequently share a beam. For $K=4$, 98\% of the test slots contain a pair of users within one beamwidth, and for $K=8$, every slot contains a pair within half a beamwidth. Such users can only be served jointly if the precoder places a deep null a fraction of a beamwidth away from the main lobe.

Fig.~\ref{fig:power} shows that all four schemes deliver similar useful power on the diagonal and differ in the interference off the diagonal. GS keeps the interference between users that are adjacent in direction within a few decibels of that of perfect CSI and well below the noise, whereas TE and BB leak about 10~dB more, which brings their total interference to about the noise power. GS is thus noise-limited, whereas TE and BB are interference-limited. Fig.~\ref{fig:leak} shows that this gap arises within one beamwidth, where TE and BB leak 9 to 14~dB more than GS. With RZF, the interference of the prediction pipeline saturates beyond 1.5 beamwidths, since its error spreads over all directions, whereas the error of the ephemeris-based estimate is confined to the envelope.

\begin{figure*}[!t]
\centering
\input{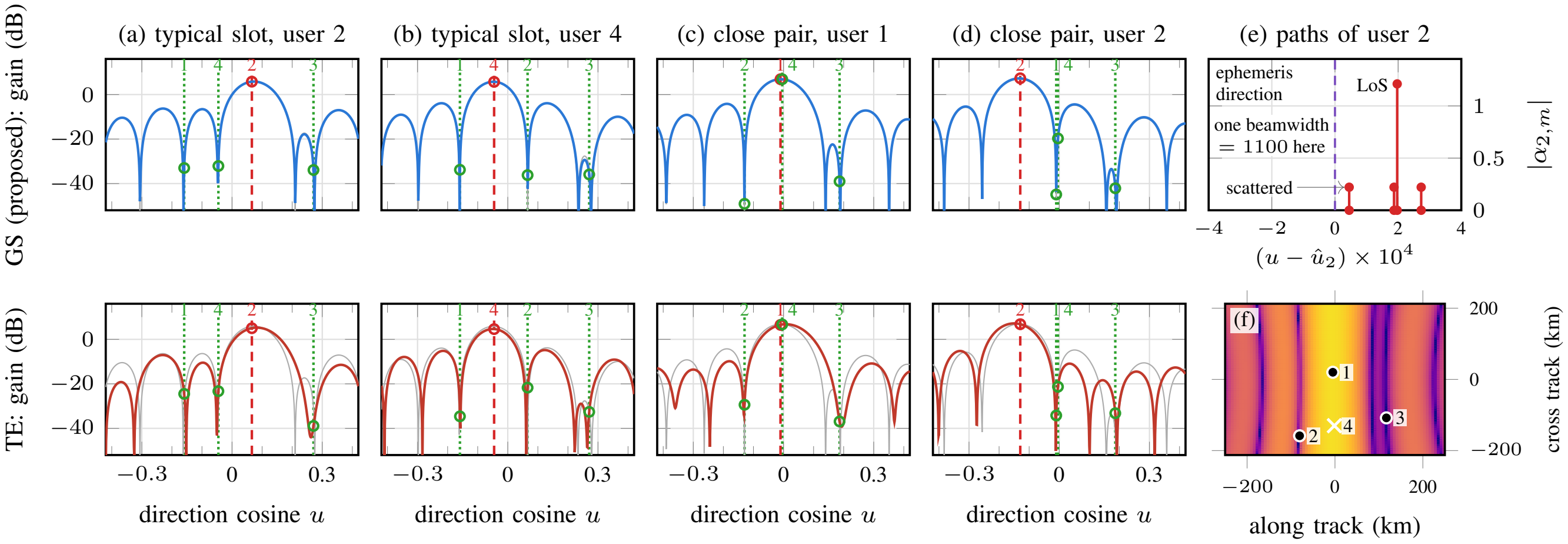}
\caption{Beam patterns $|\vect{a}(u)^{\sf T}\vect{w}_k|^2$ of GS (top) and TE (bottom), with perfect-CSI WMMSE in gray. Red dashed and green dotted lines mark the ephemeris directions of the served user and of the other users, and circles mark the gain toward each user. (a), (b) Typical slot, in which the users are 1.0 to 3.9 beamwidths apart. (c), (d) Slot in which users 1 and 4 are 0.05 beamwidths but 150~km apart. (e) Directions and gains of the paths of user 2 in the typical slot. (f) Ground footprint of GS beam 1 of (c), with the color scale of Fig.~\ref{fig:power}, the served users (circles) and the switched-off user 4 (cross).}
\label{fig:beams}
\end{figure*}

Fig.~\ref{fig:beams} illustrates these effects in two test slots. In the typical slot of Fig.~\ref{fig:beams}(a) and (b), GS places deep nulls at the ephemeris directions of the other users, closely matching the perfect-CSI pattern, whereas TE points its main lobes correctly but misplaces its nulls. The ephemeris directions suffice for such nulls, since the paths of user 2 depart within 1/400 of a beamwidth of its ephemeris direction (Fig.~\ref{fig:beams}(e)). In the slot of Fig.~\ref{fig:beams}(c) and (d), users 1 and 4 have nearly the same along-track position. The ULA forms fan beams that cover strips across the track (Fig.~\ref{fig:beams}(f)), and no precoder can separate two users in the same strip. GS, TE and perfect-CSI WMMSE therefore switch user 4 off, whereas ephemeris RZF serves both users of the pair, each of which receives almost as much interference as useful power.

\subsection{Content of the Feedback Messages}

\begin{figure}[!t]
\centering
\begin{tikzpicture}
\begin{groupplot}[group style={group size=2 by 2, horizontal sep=4.5mm, vertical sep=6mm},
  scale only axis, width=3.3cm, height=2.0cm, xmin=-1.08, xmax=1.08, ymin=-1.08, ymax=1.08,
  xtick=\empty, ytick=\empty, grid=none, title style={yshift=-1.2ex}]
\nextgroupplot[title={(a) GS, colored by $20\log_{10}|g_k|$}, colormap name=plasma, point meta min=-7, point meta max=5]
\addplot[scatter, only marks, mark=*, mark size=0.55pt, scatter/use mapped color={draw opacity=0, fill=mapped color}, point meta=\thisrow{env}] table[x=gsx, y=gsy] {figures_v15/data/latent.dat};
\nextgroupplot[title={(b) GS, colored by $u_{k,1}$}, colormap name=cividis, point meta min=-0.32, point meta max=0.32]
\addplot[scatter, only marks, mark=*, mark size=0.55pt, scatter/use mapped color={draw opacity=0, fill=mapped color}, point meta=\thisrow{u}] table[x=gsx, y=gsy] {figures_v15/data/latent.dat};
\nextgroupplot[title={(c) TE, colored by $20\log_{10}|g_k|$}, colormap name=plasma, point meta min=-7, point meta max=5, colorbar horizontal, colorbar style={height=1.6mm, xticklabel style={font=\fontsize{6}{7}\selectfont}, xlabel={envelope (dB)}, xlabel style={font=\scriptsize, yshift=1.0ex}, at={(0.5,-0.06)}, anchor=north}]
\addplot[scatter, only marks, mark=*, mark size=0.55pt, scatter/use mapped color={draw opacity=0, fill=mapped color}, point meta=\thisrow{env}] table[x=tex, y=tey] {figures_v15/data/latent.dat};
\nextgroupplot[title={(d) TE, colored by $u_{k,1}$}, colormap name=cividis, point meta min=-0.32, point meta max=0.32, colorbar horizontal, colorbar style={height=1.6mm, xticklabel style={font=\fontsize{6}{7}\selectfont}, xlabel={direction $u$}, xlabel style={font=\scriptsize, yshift=1.0ex}, at={(0.5,-0.06)}, anchor=north}]
\addplot[scatter, only marks, mark=*, mark size=0.55pt, scatter/use mapped color={draw opacity=0, fill=mapped color}, point meta=\thisrow{u}] table[x=tex, y=tey] {figures_v15/data/latent.dat};
\end{groupplot}
\end{tikzpicture}
\caption{Two-dimensional t-SNE embedding of 750 feedback messages $\vect{z}_k$ before quantization for (a), (b) GS and (c), (d) TE, colored by the envelope $20\log_{10}|g_k|$ and by the LoS direction $u_{k,1}$ at the measurement instant.}
\label{fig:latent}
\vspace{-5mm}
\end{figure}
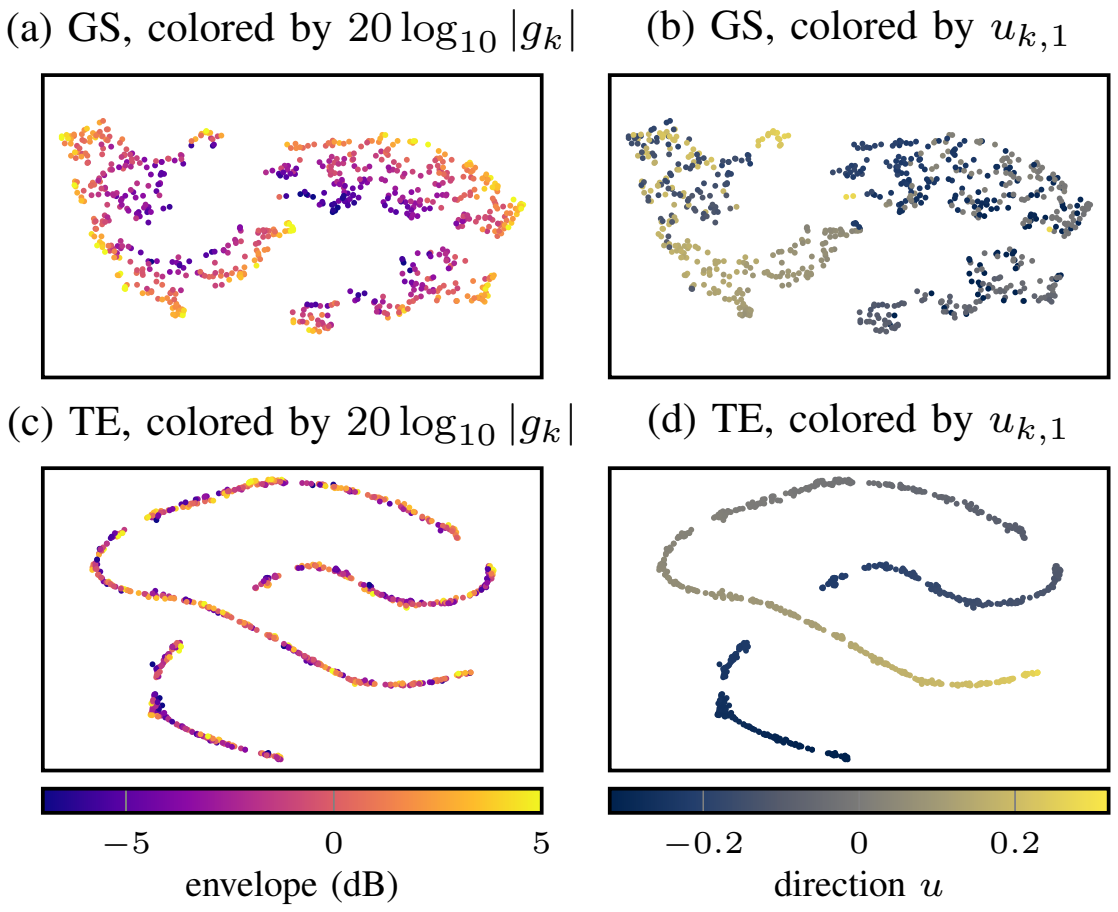

\begin{table}[!t]
\centering
\caption{Cross-Validated $R^2$ of Ridge (Lin.) and 15-Nearest-Neighbor (15-NN) Regression of Channel Quantities on the Latent Vector $\vect{z}_k$}
\label{tab:probe}
\footnotesize
\setlength{\tabcolsep}{3pt}
\begin{tabular}{lcccccc}
\hline
 & \multicolumn{2}{c}{\textbf{GS}} & \multicolumn{2}{c}{\textbf{BB}} & \multicolumn{2}{c}{\textbf{TE}} \\
\textbf{Target} & \textbf{lin.} & \textbf{15-NN} & \textbf{lin.} & \textbf{15-NN} & \textbf{lin.} & \textbf{15-NN} \\
\hline
envelope $20\log_{10}|g_k|$ & 0.76 & 0.85 & 0.13 & 0.83 & 0.00 & 0.74 \\
large-scale gain $\beta_k$ (dB) & 0.36 & 0.38 & 0.07 & 0.35 & 0.00 & 0.27 \\
direction $u_{k,1}$ & 0.20 & 0.52 & 0.33 & 0.75 & 0.94 & 1.00 \\
phase $\cos\angle g_k$ & 0.03 & 0.44 & $-0.01$ & 0.11 & $-0.01$ & 0.03 \\
phase $\sin\angle g_k$ & 0.10 & 0.42 & 0.00 & 0.10 & $-0.01$ & 0.02 \\
\hline
\end{tabular}
\end{table}

The feedback messages show which quantities each scheme has learned to convey. Fig.~\ref{fig:latent} visualizes them by t-distributed stochastic neighbor embedding (t-SNE) \cite{vandermaaten2008visualizing}, as in our terrestrial study \cite{bucchignani2026interpretability}, and Table~\ref{tab:probe} quantifies their content by regression of the channel quantities at the measurement instant on $\vect{z}_k$, with five-fold cross-validation over 12{,}288 reports. The TE messages lie on one-dimensional curves along which the direction varies smoothly, and a linear function of $\vect{z}_k$ explains 94\% of the variance of $u_{k,1}$. TE thus behaves as in a terrestrial cell, where the user directions are worth describing, but on the LEO downlink, it spends its bits on a quantity that the orbit provides at no cost. The GS messages are instead ordered by the envelope. Since GS starts from the BB encoder, the training through the WMMSE head has moved the content of the messages from the direction toward the envelope, the only quantity that the satellite cannot compute. TE with ephemeris likewise conveys the envelope (linear $R^2$ of 0.86) and not the direction (0.00), but gains nothing in sum rate.

\subsection{Selection Among Co-Directional Users}\label{sec:res_select}

\begin{figure*}[!t]
\centering
\input{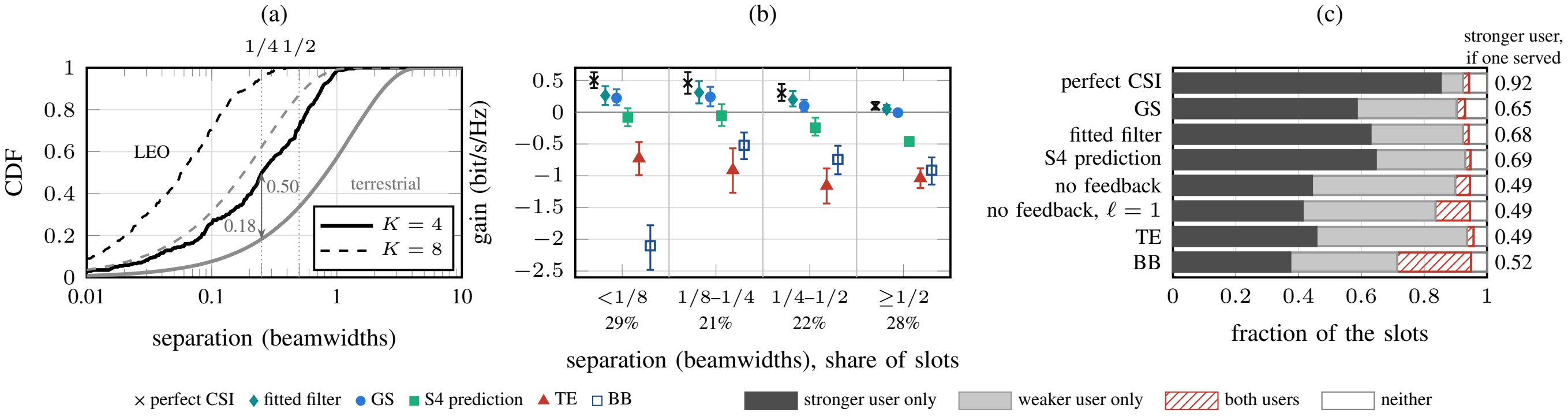}
\caption{(a) CDF of the separation $|u_j-u_k|$ of the closest pair of users in a slot, in units of the beamwidth $1.77/N_t$, for the LEO test sets and for a terrestrial 120-degree sector with the same array. 
(b) Sum-rate gain over zero-feedback ephemeris WMMSE versus the separation of the closest pair, with 95\% confidence intervals and the share of the slots in each interval. 
(c) Serving decisions in the slots for which the closest pair is within a quarter beamwidth, with served users as in Fig.~\ref{fig:power}.
The numbers give the share of the slots with one served user of the pair in which this user has the larger envelope at the time of use. In (b) and (c), $K=4$, and the estimates of all schemes except GS are scaled by the level $\ell=0.75$ learned by GS unless stated otherwise.}
\label{fig:closepairs}
\vspace{-5mm}
\end{figure*}

Fig.~\ref{fig:closepairs} examines the slots in which two users share a beam. Seen from an altitude of 600~km, the user region spans only about six beamwidths along the track, compared with about 16 for a terrestrial 120-degree sector with the same array. For $K=4$, the closest pair is therefore within a quarter beamwidth in half of the LEO slots but in fewer than one in five sector drops (Fig.~\ref{fig:closepairs}(a)). Co-directional users are the rule rather than the exception on the LEO downlink.

These slots are also where the CSI matters (Fig.~\ref{fig:closepairs}(b)). The half of the slots with a pair within a quarter beamwidth accounts for almost three quarters of the gain of perfect CSI over zero feedback, and GS and the fitted filter obtain their gains in the same slots. The S4 prediction gains nothing there and loses where the users are well separated, since its direction error leaks interference. TE loses at every separation, and BB loses most when two users nearly coincide.

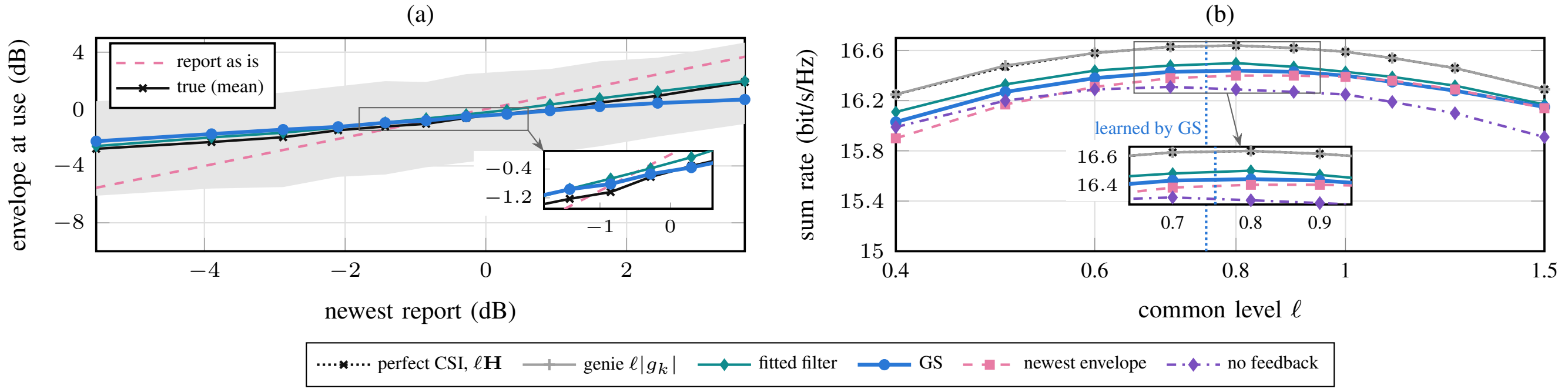
\begin{figure*}[!t]
\centering
\begin{tikzpicture}
\begin{groupplot}[group style={group size=2 by 1, horizontal sep=17mm}, scale only axis, width=7.3cm, height=2.4cm, title style={yshift=-1.3ex}]
\nextgroupplot[title={(a)}, xlabel={newest report (dB)}, ylabel={envelope at use (dB)},
  xmin=-5.537, xmax=3.679, ymin=-10, ymax=5, xtick={-4,-2,0,2}, ytick={-8,-4,0,4},
  legend style={font=\fontsize{6}{7}\selectfont, at={(0.02,0.98)}, anchor=north west, row sep=-1.5pt, inner sep=1.5pt}]
\addplot[fill=gray!20, draw=none, forget plot] coordinates {(-5.537,0.5552) (-3.898,0.8984) (-2.881,1.158) (-2.099,1.599) (-1.43,1.963) (-0.8485,1.904) (-0.2798,2.457) (0.2988,2.647) (0.9111,2.813) (1.617,3.36) (2.441,3.609) (3.679,4.673) (3.679,-1.048) (2.441,-1.936) (1.617,-2.617) (0.9111,-3.095) (0.2988,-3.401) (-0.2798,-3.745) (-0.8485,-4.094) (-1.43,-4.604) (-2.099,-4.765) (-2.881,-5.487) (-3.898,-5.589) (-5.537,-6.095)} -- cycle;
\addplot[cold, thick, dashed] coordinates {(-5.537,-5.537) (3.679,3.679)}; \addlegendentry{report as is}
\addplot[cwmmse, thick, mark=x, mark size=1.6pt] coordinates {(-5.537,-2.795) (-3.898,-2.319) (-2.881,-1.982) (-2.099,-1.491) (-1.43,-1.225) (-0.8485,-1.038) (-0.2798,-0.6185) (0.2988,-0.3162) (0.9111,-0.04067) (1.617,0.4543) (2.441,0.9254) (3.679,1.905)}; \addlegendentry{true (mean)}
\addplot[cgain, thick, mark=diamond*, mark size=1.4pt, forget plot] coordinates {(-5.537,-2.603) (-3.898,-1.992) (-2.881,-1.667) (-2.099,-1.303) (-1.43,-0.9494) (-0.8485,-0.6662) (-0.2798,-0.3814) (0.2988,-0.07337) (0.9111,0.3168) (1.617,0.7545) (2.441,1.24) (3.679,1.967)};
\addplot[cgs, very thick, mark=*, mark size=1.2pt, forget plot] coordinates {(-5.537,-2.264) (-3.898,-1.753) (-2.881,-1.446) (-2.099,-1.25) (-1.43,-0.9601) (-0.8485,-0.8147) (-0.2798,-0.5381) (0.2988,-0.3577) (0.9111,-0.1073) (1.617,0.1787) (2.441,0.4213) (3.679,0.6715)};
\draw[black!60, thin] (axis cs:-1.8,-1.5) rectangle (axis cs:0.6,0.1);
\coordinate (zbea) at (axis cs:0.6,-1.5);
\coordinate (ipea) at (rel axis cs:0.6900,0.4700);
\nextgroupplot[title={(b)}, xlabel={common level $\ell$}, ylabel={sum rate (bit/s/Hz)}, xmode=log,
  xmin=0.4, xmax=1.5, xtick={0.4,0.6,0.8,1,1.5}, xticklabels={0.4,0.6,0.8,1,1.5}, ymin=15, ymax=16.7, ytick={15,15.4,15.8,16.2,16.6},
  yticklabel style={/pgf/number format/fixed, /pgf/number format/precision=1},
  legend to name=leg:lev, legend columns=6,
  legend style={font=\fontsize{6}{7}\selectfont, /tikz/every even column/.append style={column sep=4pt}}]
\addplot[cwmmse, thick, densely dotted, mark=x, mark size=1.6pt, mark options={solid}] coordinates {(0.4,16.25) (0.5,16.47) (0.6,16.58) (0.7,16.63) (0.8,16.64) (0.9,16.62) (1,16.59) (1.1,16.54) (1.25,16.46) (1.5,16.29)}; \addlegendentry{perfect CSI, $\ell\vect{H}$}
\addplot[cwmmse!40, thick, mark=+, mark size=1.8pt, mark options={solid}] coordinates {(0.4,16.25) (0.5,16.48) (0.6,16.58) (0.7,16.63) (0.8,16.64) (0.9,16.62) (1,16.59) (1.1,16.54) (1.25,16.46) (1.5,16.29)}; \addlegendentry{genie $\ell|g_k|$}
\addplot[cgain, thick, mark=diamond*, mark size=1.4pt, mark options={solid}] coordinates {(0.4,16.11) (0.5,16.33) (0.6,16.44) (0.7,16.48) (0.8,16.5) (0.9,16.47) (1,16.43) (1.1,16.39) (1.25,16.32) (1.5,16.17)}; \addlegendentry{fitted filter}
\addplot[cgs, very thick, mark=*, mark size=1.2pt, mark options={solid}] coordinates {(0.4,16.03) (0.5,16.27) (0.6,16.38) (0.7,16.43) (0.8,16.44) (0.9,16.43) (1,16.4) (1.1,16.35) (1.25,16.28) (1.5,16.15)}; \addlegendentry{GS}
\addplot[cold, thick, dashed, mark=square*, mark size=1.2pt, mark options={solid}] coordinates {(0.4,15.9) (0.5,16.17) (0.6,16.31) (0.7,16.38) (0.8,16.4) (0.9,16.4) (1,16.39) (1.1,16.36) (1.25,16.29) (1.5,16.14)}; \addlegendentry{newest envelope}
\addplot[ceph, thick, dashdotted, mark=diamond*, mark size=1.6pt, mark options={solid}] coordinates {(0.4,15.99) (0.5,16.2) (0.6,16.29) (0.7,16.31) (0.8,16.29) (0.9,16.27) (1,16.25) (1.1,16.19) (1.25,16.1) (1.5,15.91)}; \addlegendentry{no feedback}
\draw[cgs, densely dotted, thick] (axis cs:0.753,15) -- (axis cs:0.753,16.7);
\node[cgs, font=\fontsize{6}{7}\selectfont, anchor=south east, inner sep=1pt] at (axis cs:0.753,15.87) {learned by GS};
\draw[black!60, thin] (axis cs:0.65,16.26) rectangle (axis cs:0.95,16.67);
\coordinate (zbeb) at (axis cs:0.785812,16.26);
\coordinate (ipeb) at (rel axis cs:0.3600,0.4900);
\end{groupplot}
\begin{axis}[name=inea, at={(ipea)}, anchor=north west, scale only axis, width=1.9cm, height=0.65cm, xmin=-1.8, xmax=0.6, ymin=-1.5, ymax=0.1, grid=none, axis background/.style={fill=white}, tick label style={font=\fontsize{6}{7}\selectfont, fill=white}, xticklabel style={fill=none}, every axis plot/.append style={mark options={solid}}, scaled ticks=false, major tick length=2pt, xtick pos=bottom, clip=true, yticklabel style={/pgf/number format/fixed, /pgf/number format/precision=1}, ytick pos=left, xtick={-1,0}, ytick={-1.2,-0.4}]
\addplot[cold, thick, dashed, forget plot] coordinates {(-5.537,-5.537) (3.679,3.679)};
\addplot[cwmmse, thick, mark=x, mark size=1.6pt, forget plot] coordinates {(-5.537,-2.795) (-3.898,-2.319) (-2.881,-1.982) (-2.099,-1.491) (-1.43,-1.225) (-0.8485,-1.038) (-0.2798,-0.6185) (0.2988,-0.3162) (0.9111,-0.04067) (1.617,0.4543) (2.441,0.9254) (3.679,1.905)};
\addplot[cgain, thick, mark=diamond*, mark size=1.4pt, forget plot] coordinates {(-5.537,-2.603) (-3.898,-1.992) (-2.881,-1.667) (-2.099,-1.303) (-1.43,-0.9494) (-0.8485,-0.6662) (-0.2798,-0.3814) (0.2988,-0.07337) (0.9111,0.3168) (1.617,0.7545) (2.441,1.24) (3.679,1.967)};
\addplot[cgs, very thick, mark=*, mark size=1.2pt, forget plot] coordinates {(-5.537,-2.264) (-3.898,-1.753) (-2.881,-1.446) (-2.099,-1.25) (-1.43,-0.9601) (-0.8485,-0.8147) (-0.2798,-0.5381) (0.2988,-0.3577) (0.9111,-0.1073) (1.617,0.1787) (2.441,0.4213) (3.679,0.6715)};
\end{axis}
\draw[-{Stealth[length=1.5mm, width=1.1mm]}, black!60, thin] (zbea) -- (inea.north west);
\begin{axis}[name=ineb, at={(ipeb)}, anchor=north west, scale only axis, width=2.5cm, height=0.65cm, xmin=0.65, xmax=0.95, ymin=16.26, ymax=16.67, grid=none, axis background/.style={fill=white}, tick label style={font=\fontsize{6}{7}\selectfont, fill=white}, xticklabel style={fill=none}, every axis plot/.append style={mark options={solid}}, scaled ticks=false, major tick length=2pt, xtick pos=bottom, clip=true, yticklabel style={/pgf/number format/fixed, /pgf/number format/precision=1}, ytick pos=left, xmode=log, xtick={0.7,0.8,0.9}, xticklabels={0.7,0.8,0.9}, ytick={16.4,16.6}]
\addplot[cwmmse, thick, densely dotted, mark=x, mark size=1.6pt, mark options={solid}, forget plot] coordinates {(0.4,16.25) (0.5,16.47) (0.6,16.58) (0.7,16.63) (0.8,16.64) (0.9,16.62) (1,16.59) (1.1,16.54) (1.25,16.46) (1.5,16.29)};
\addplot[cwmmse!40, thick, mark=+, mark size=1.8pt, mark options={solid}, forget plot] coordinates {(0.4,16.25) (0.5,16.48) (0.6,16.58) (0.7,16.63) (0.8,16.64) (0.9,16.62) (1,16.59) (1.1,16.54) (1.25,16.46) (1.5,16.29)};
\addplot[cgain, thick, mark=diamond*, mark size=1.4pt, mark options={solid}, forget plot] coordinates {(0.4,16.11) (0.5,16.33) (0.6,16.44) (0.7,16.48) (0.8,16.5) (0.9,16.47) (1,16.43) (1.1,16.39) (1.25,16.32) (1.5,16.17)};
\addplot[cgs, very thick, mark=*, mark size=1.2pt, mark options={solid}, forget plot] coordinates {(0.4,16.03) (0.5,16.27) (0.6,16.38) (0.7,16.43) (0.8,16.44) (0.9,16.43) (1,16.4) (1.1,16.35) (1.25,16.28) (1.5,16.15)};
\addplot[cold, thick, dashed, mark=square*, mark size=1.2pt, mark options={solid}, forget plot] coordinates {(0.4,15.9) (0.5,16.17) (0.6,16.31) (0.7,16.38) (0.8,16.4) (0.9,16.4) (1,16.39) (1.1,16.36) (1.25,16.29) (1.5,16.14)};
\addplot[ceph, thick, dashdotted, mark=diamond*, mark size=1.6pt, mark options={solid}, forget plot] coordinates {(0.4,15.99) (0.5,16.2) (0.6,16.29) (0.7,16.31) (0.8,16.29) (0.9,16.27) (1,16.25) (1.1,16.19) (1.25,16.1) (1.5,15.91)};
\draw[cgs, densely dotted, thick] (axis cs:0.753,16.26) -- (axis cs:0.753,16.67);
\end{axis}
\draw[-{Stealth[length=1.5mm, width=1.1mm]}, black!60, thin] (zbeb) -- (ineb.north);
\node[anchor=north] at ($(group c1r1.south)!0.5!(group c2r1.south)+(0,-9mm)$) {\pgfplotslegendfromname{leg:lev}};
\end{tikzpicture}
\caption{Processing of the delayed reports. (a) Mean envelope at the time of use with its 10\% to 90\% range (gray), and mean estimates of the fitted filter and of GS, after removal of the common offset of GS, versus the envelope of the newest report. (b) WMMSE sum rate on the ephemeris steering vectors versus a common level $\ell$, where the GS estimates are first divided by their learned level (dotted line) and $\ell$ multiplies the channel for perfect CSI.}
\label{fig:envelope}
\vspace{-5mm}
\end{figure*}

\begin{figure*}[!t]
\centering
\input{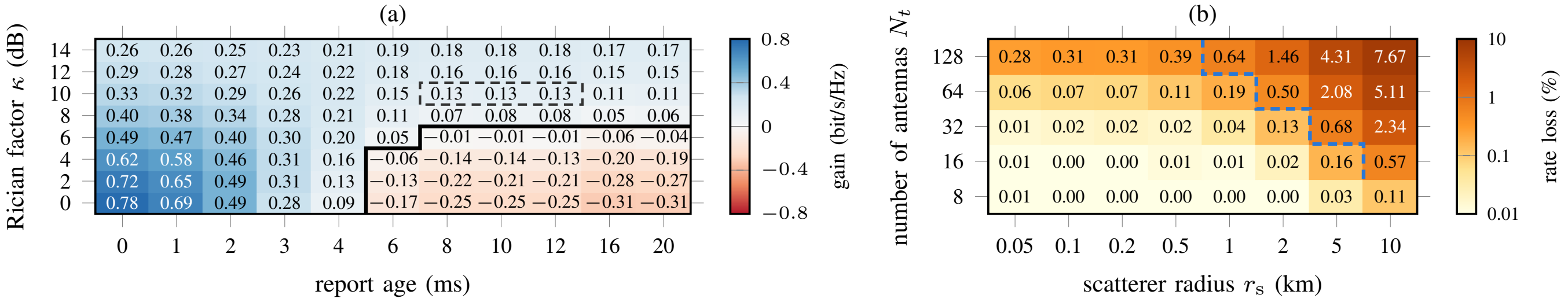}
\caption{(a) Sum-rate gain of WMMSE with the envelope of one unquantized LS report over zero-feedback ephemeris WMMSE versus the report age and the Rician factor $\kappa$, with zero gain on the solid line and the default setting in the dashed box. (b) Sum-rate loss of ephemeris WMMSE with the genie envelope relative to perfect-CSI WMMSE versus $N_t$ and $r_{\rm s}$, on a separate set of 128 episodes. Left of the dashed line, the bound of Lemma~\ref{lem:collapse} is below 1\%.}
\vspace{-3mm}
\label{fig:heatmap}
\end{figure*}

Fig.~\ref{fig:closepairs}(c) reveals what the CSI decides in these slots. WMMSE rarely serves two users within a quarter beamwidth of each other, since a null toward one of them would remove most of the array gain toward the other. It switches one of them off, and the CSI has to decide which one. Perfect CSI keeps the user with the larger envelope at the time of use in nine of ten such slots. Without feedback, the precoder cannot tell which user is stronger and selects at chance level, and TE does no better, although its messages carry the envelope in a nonlinear form (Table~\ref{tab:probe}). The feedback of GS, the fitted filter and the S4 prediction raises the share of correct choices to about two thirds, but not further, since the fast part of the envelope has decorrelated when the report is used. The few feedback bits thus act mainly as a selection signal that ranks co-directional users by their slowly varying gain, which is consistent with 2-bit reports performing as well as 16-bit reports. BB, in contrast, serves both users of a pair about ten times as often as perfect CSI and GS, although it receives their ephemeris directions.

\subsection{Use of the Delayed Reports}\label{sec:res_envelope}

\begin{figure*}[!t]
\centering
\input{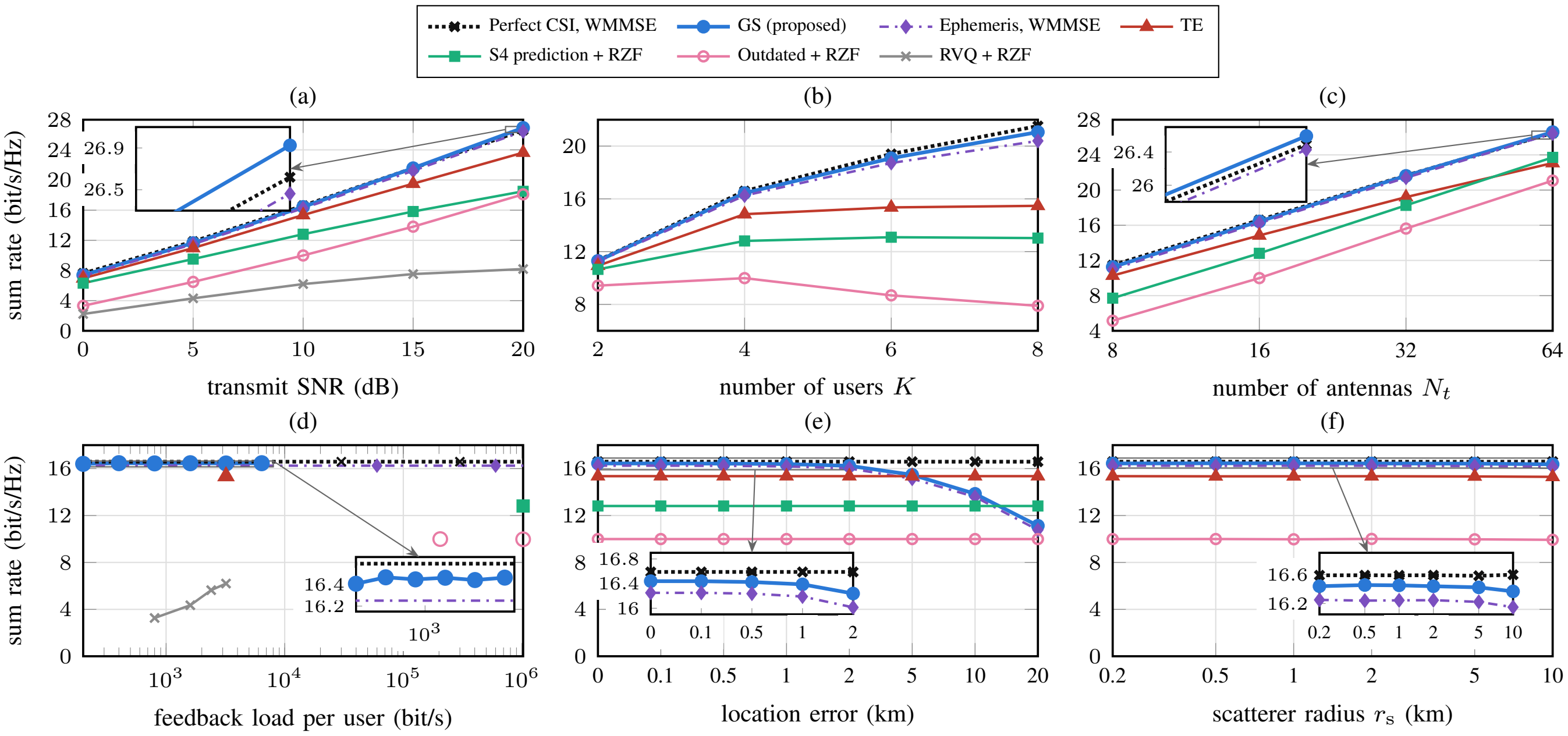}
\caption{Sum rate {of the main schemes of Table~\ref{tab:default}} versus (a) the transmit SNR, (b) the number of users $K$, (c) the number of antennas $N_t$, (d) the feedback load per user, (e) the standard deviation of the location error per axis and (f) the scatterer radius $r_{\rm s}$. Unless varied, $K=4$, $N_t=16$, the SNR is 10~dB and RVQ uses $B=16$. In (a) to (c), the learned schemes and S4 are fine-tuned or retrained for each point. In (d), GS and RVQ use $B\in\{1,2,4,8,16,32\}$ and $\{4,8,12,16\}$ bits every 5~ms, outdated CSI is reported every 5 or 1~ms, and the horizontal lines show perfect CSI and {ephemeris WMMSE}.}
\vspace{-1mm}
\label{fig:sweeps}
\end{figure*}

Fig.~\ref{fig:envelope}(a) shows how GS turns the delayed reports into envelope estimates. The mean envelope at the time of use rises by only about half a decibel per decibel of the newest report, since half of the deviation of a report has vanished when the report is used. A report used as it is therefore overstates the fluctuations. The fitted filter follows this conditional mean, and GS shrinks the reports even more strongly toward the mean.

Fig.~\ref{fig:envelope}(b) reveals the second operation that GS learns, the choice of the common level $\ell$, which sets the noise variance $\sigma^2/\ell^2$ assumed by the solver (Section~\ref{sec:gs}). For every estimate, including perfect CSI, the sum rate peaks at $\ell=0.7$ to 0.8, i.e., when the solver assumes an SNR 2 to 3~dB below the actual one. At a lower SNR, serving one user of a co-directional pair pays off more than separating both users by deep nulls, and without feedback, $\ell=0.75$ indeed more than halves the fraction of the close-pair slots in which both users are served. The level thus acts as a threshold for switching users off and steers the nonconvex WMMSE iterations toward a better stationary point, which more iterations at the actual SNR do not reach. GS learns a level of 0.753 without supervision, at the maximum of its curve. With its level selected on a separate set, the fitted filter slightly exceeds GS. The value of the learned scheme thus lies not in a sum rate beyond the reach of model-based estimation but in having found, from the sum rate alone, which CSI to feed back, how to discount stale reports and at which level to operate the solver.

\subsection{Value of Envelope Feedback and Validity of the Geometric Model}\label{sec:res_heatmap}

Fig.~\ref{fig:heatmap}(a) shows when envelope feedback is beneficial. A fresh envelope report gains almost as much as the genie envelope, but the gain decreases as the report ages, as expected from the differential Doppler (Proposition~\ref{prop:envelope}). For $\kappa\leq6$~dB, the gain turns negative before the default report age, and for larger Rician factors, the LoS component keeps it positive but small. {In AoI terms, the value of a report is a nonlinear function of its age, set by the envelope autocovariance of Proposition~\ref{prop:envelope}, and a stale envelope should be discounted according to its age, as GS does, rather than used as it is.}

Fig.~\ref{fig:heatmap}(b) quantifies the accuracy of the structure $\vect{h}_k\approx g_k\vect{a}(\hat u_k)$. Where the bound of Lemma~\ref{lem:collapse} is below 1\%, the measured loss does not exceed 0.4\%. Beyond this region, the scattered paths spread over a considerable fraction of the beam, and the loss grows to several percent for 128 antennas and scatterer radii of several kilometers.

\subsection{Impact of the System Parameters}\label{sec:res_sweeps}

Fig.~\ref{fig:sweeps}(a) to (c) confirm the interference limitation of {TE. Its} interference grows with the transmit power and with the number of users, and the margin of GS over TE widens from a fraction of a bit/s/Hz at 0~dB and for $K=2$ to several bit/s/Hz at 20~dB and for $K=8$. {TE remains} below zero-feedback ephemeris WMMSE in all three sweeps. This margin exceeds the run-to-run variation of about 0.2~bit/s/Hz except at 0~dB and for $K=2$. The quantization and prediction errors of RVQ and S4 likewise cause interference that grows with the SNR \cite{jindal2006mimo}. A larger array narrows the beams and separates more pairs, and the prediction pipeline overtakes TE at $N_t=64$ but remains below GS. Over all three sweeps, GS achieves at least 97\% of the perfect-CSI WMMSE sum rate.

Fig.~\ref{fig:sweeps}(d) places the schemes on the rate-feedback plane, where they form two groups. The schemes that describe the channel vector remain in the lower part, even with {1.02~Mbit/s for outdated CSI and S4, as do SQ, LSTM and DR-S4 (Table~\ref{tab:default})}, whereas the schemes that use the ephemeris start in the upper part at zero feedback. GS reaches its full sum rate with 2 bits per report, i.e., with more than three orders of magnitude less feedback than the predictors, as expected if 2 bits already convey the slowly varying part of the envelope (Remark~\ref{rem:slow}). Even a single bit lets GS select the stronger user of a co-directional pair about as often as 16 bits do, although one of three training runs did not learn to use it.

Fig.~\ref{fig:sweeps}(e) and (f) test the geometric model without retraining. The location error perturbs the ephemeris directions but not the channel. The schemes that rely on these directions lose little up to a standard deviation of 2~km per axis, about 3\% of the beamwidth. For larger errors, the nulls miss the users, and GS falls below TE at 10~km, since TE does not use the location. NTN terminals, however, know their position from GNSS far more accurately than 2~km \cite{lin2021fivegspace}. Over the scatterer radius, every scheme keeps its sum rate within about 0.1~bit/s/Hz up to $r_{\rm s}=10$~km, although radii of several kilometers violate the narrowband model and serve only as a stress test.

\subsection{{Other Channel Models}}\label{sec:res_channels}

\begin{table}[!t]
\centering
\caption{{Sum Rate (bit/s/Hz) for Other Small-Scale Fading Models}}
\label{tab:channels}
\footnotesize
\setlength{\tabcolsep}{2.6pt}
\begin{tabular}{lccccccc}
\hline
\textbf{Model} & \textbf{Perfect} & \textbf{No fb.} & \textbf{Filter} & \textbf{GS} & \textbf{TE} & \textbf{S4} & \textbf{Outd.} \\
\hline
NTN-TDL-A & 15.38 & 14.47 & 14.66 & 14.63 & 13.54 & 10.94 & 11.35 \\
NTN-TDL-C & 16.68 & 16.27 & 16.50 & 16.45 & 15.45 & 16.15 & 13.66 \\
Shad.\ Rician AS & 16.01 & 15.46 & 15.53 & 15.53 & 14.66 & 15.06 & 12.54 \\
Shad.\ Rician FHS & 15.22 & 14.42 & 14.44 & 14.42 & 13.44 & 11.00 & 11.06 \\
\hline
\end{tabular}

\end{table}

{\emph{The conclusions carry over to other small-scale fading models.} Table~\ref{tab:channels} replaces the fading by the NTN-TDL-A (non-LoS) and NTN-TDL-C (LoS) tap powers of 3GPP \cite{3gpp38811} with log-normal shadowing and by the shadowed-Rician model \cite{abdi2003new} with average (AS) and frequent heavy shadowing (FHS). As in the NTN cluster-delay-line models, all taps depart in the LoS direction, and their diffuse parts fade with the Jakes spectrum at 3~km/h. The channels thus remain rank one, and only the statistics of the envelope change. GS and TE are retrained for each model, and S4 where this helps. Zero-feedback ephemeris WMMSE then achieves 94\% to 98\% of the perfect-CSI sum rate, outdated CSI, S4 and TE remain below it, and GS stays within 0.05~bit/s/Hz of the fitted filter. Since only the slowly varying part of the envelope survives the report age, the reports gain about 0.2~bit/s/Hz with log-normal shadowing and at most 0.07~bit/s/Hz with shadowed-Rician fading.}

\section{Conclusion}\label{sec:conclusion}
This paper has studied which CSI a LEO satellite needs from its users to precode a multi-user downlink when each report is several milliseconds old at the time of use. We have separated the CSI into the part that the orbit determines and the part that only the users can observe, bounded the error of this separation and built the feedback, the on-board fusion of the delayed reports and the precoder around it. The resulting scheme has stayed close to perfect-CSI precoding with short learned reports and has tolerated location errors far larger than those of satellite navigation.

The interpretability analysis has explained these results. The sum rate is governed by the direction error of the CSI, which the orbit keeps far below the level that affects the sum rate, whereas pilot noise and quantization keep every pilot-based estimate of the channel vector that we have considered above it. The envelope loses its fast component before a report is used, and only its slowly varying part remains to be conveyed. Since users share a beam in most slots, the feedback mainly decides which user of such a pair is served, and precoders that map the reports directly to beamforming vectors do not form the deep nulls that these pairs require. Trained only for the sum rate, the proposed scheme has learned to report the envelope, to shrink stale reports toward their mean and to let its solver assume a lower SNR, and a fitted filter that performs these steps explicitly matches it. Feedback for LEO downlinks should therefore describe only what the orbit cannot predict, and learning should supply the inputs of a model-based solver rather than replace it. {These results hold for a geometry-based channel model and, in terms of the sum rate, for 3GPP NTN and shadowed-Rician fading, with fixed or slowly moving users, ideal Doppler pre-compensation and an error-free feedback link, and the along-track ULA resolves only one direction.} 

\section*{Acknowledgment}
The authors acknowledge the use of OpenAI Codex (\texttt{GPT-6 Astra})
for manuscript proofreading and literature review (\hyperref[sec:intro]{\S\ref*{sec:intro}}),
refinement of the technical presentation
(\hyperref[sec:model]{\S\ref*{sec:model}}--%
\hyperref[sec:baselines]{\S\ref*{sec:baselines}}),
and development of simulation code
(\hyperref[sec:results]{\S\ref*{sec:results}}).
The authors take full responsibility for the accuracy and
originality of this work.

\appendices
\section{Proof of Lemma~\ref{lem:collapse}}\label{app:collapse}
Let $\vect{p}_{\rm s}$ denote the position of the satellite, $\vect{p}_k$ that of user $k$ and $\vect{p}_{k,m}$ that of the scatterer of path $m$, with $\vect{p}_{k,1}=\vect{p}_k$ for the LoS path and $\|\vect{p}_{k,m}-\vect{p}_k\|\leq r_{\rm s}$, and let $\vect{r}_m=\vect{p}_{k,m}-\vect{p}_{\rm s}$. For nonzero vectors, $\|\vect{x}-\vect{y}\|^2=(\|\vect{x}\|-\|\vect{y}\|)^2+\|\vect{x}\|\|\vect{y}\|\,\|\vect{x}/\|\vect{x}\|-\vect{y}/\|\vect{y}\|\|^2$ holds. Since the user and the scatterers lie on the surface of the Earth, $\|\vect{r}_m\|\geq h_{\rm sat}$ for all $m$. Hence, $\|\vect{d}_{k,m}-\vect{d}_{k,1}\|\leq\|\vect{r}_m-\vect{r}_1\|/\sqrt{\|\vect{r}_m\|\|\vect{r}_1\|}\leq r_{\rm s}/h_{\rm sat}=\delta$. The direction cosine along the array is a component of the unit direction vector in the body frame. Therefore, $|u_{k,m}-u_{k,1}|\leq\delta$. For a centered half-wavelength ULA and $x_m=u_{k,m}-u_{k,1}$, we have $\varrho_m\triangleq\vect{a}(u_{k,1})^{\sf H}\vect{a}(u_{k,m})/N_t=\frac{1}{N_t}\sum_{i}\cos(\pi ix_m)$,
since the imaginary parts of $e^{j\pi ix_m}$ cancel by the symmetry of the indices. With $\cos y\geq1-y^2/2$ and $\frac{1}{N_t}\sum_ii^2=(N_t^2-1)/12$, we obtain $\varrho_m\geq1-\pi^2x_m^2(N_t^2-1)/24\geq1-\epsilon(\delta)/2$. Let $\vect{\Pi}^{\perp}=\vect{I}_{N_t}-\vect{a}_1\vect{a}_1^{\sf H}/N_t$ with $\vect{a}_1=\vect{a}(u_{k,1})$. Since $\vect{\Pi}^{\perp}\vect{a}_1=\vect{0}$, we have $\vect{e}_k=\vect{\Pi}^{\perp}\vect{h}_k=\sum_{m\geq2}\alpha_{k,m}\vect{\Pi}^{\perp}\vect{a}(u_{k,m})$ and $\|\vect{\Pi}^{\perp}\vect{a}(u_{k,m})\|^2=N_t(1-\varrho_m^2)\leq2N_t(1-\varrho_m)\leq N_t\epsilon(\delta)$, where the first inequality holds since $(1-\varrho_m)^2\geq0$. By the triangle and the Cauchy--Schwarz inequalities, $\|\vect{e}_k\|^2\leq(M-1)\sum_{m\geq2}|\alpha_{k,m}|^2N_t\epsilon(\delta)=(M-1)N_t\epsilon(\delta)\beta_k/(\kappa+1)$, which is \eqref{eq:collapse}.

\vspace{-2mm}
\section{Proof of Proposition~\ref{prop:envelope}}\label{app:envelope}
By \eqref{eq:doppler}, $\nu_{k,m}=(f_c/c)\vect{v}_{\rm sat}^{\sf T}(\vect{d}_{k,m}-\vect{d}_{k,1})$, and the bound follows from the Cauchy--Schwarz inequality and the bound on $\|\vect{d}_{k,m}-\vect{d}_{k,1}\|$ in Appendix~\ref{app:collapse}. Since $\vect{a}(u_{k,1})^{\sf H}\vect{a}(u_{k,m})=N_t\varrho_m$ with $\varrho_1=1$, $g_k=\sum_m\varrho_m\alpha_{k,m}$ holds exactly. After the common LoS phase is removed, $\rho_k(t)=\sum_m\tilde P_m+\sum_{m\neq m'}\sqrt{\tilde P_m\tilde P_{m'}}e^{j\Psi_{mm'}(t)}$ with $\Psi_{mm'}(t)=\phi_{k,m}-\phi_{k,m'}+2\pi(\nu_{k,m}-\nu_{k,m'})t$. Grouping each unordered pair gives $X_{mm'}(t)=2\sqrt{\tilde P_m\tilde P_{m'}}\cos\Psi_{mm'}(t)$. For independent uniform phases, the terms $X_{mm'}$ have zero mean, the terms of distinct pairs are uncorrelated at any two time instants, since every term of their product contains a random phase after the product-to-sum identity, and $\Exp[X_{mm'}(t)X_{mm'}(t+\tau)]=2\tilde P_m\tilde P_{m'}\cos(2\pi(\nu_{k,m}-\nu_{k,m'})\tau)$. Summing over the pairs yields \eqref{eq:envcorr} and $\mathrm{Var}[\rho_k]=2\sum_{m<m'}\tilde P_m\tilde P_{m'}$. Since $(1-2\epsilon(\delta))P_mP_{m'}\leq\tilde P_m\tilde P_{m'}\leq P_mP_{m'}$, this variance deviates from $2\sum_{m<m'}P_mP_{m'}$ by a relative error of at most $2\epsilon(\delta)$. With $P_1=\kappa/(\kappa+1)$ and $P_m=1/((\kappa+1)(M-1))$, the pairs of the LoS path with a scattered path contribute $2\kappa/(\kappa+1)^2$ to the latter sum, and the pairs of scattered paths contribute $\frac{M-2}{M-1}/(\kappa+1)^2$.

\bibliographystyle{IEEEtran}
\bibliography{refs}

\begin{thebibliography}{10}
\providecommand{\url}[1]{#1}
\csname url@samestyle\endcsname
\providecommand{\newblock}{\relax}
\providecommand{\bibinfo}[2]{#2}
\providecommand{\BIBentrySTDinterwordspacing}{\spaceskip=0pt\relax}
\providecommand{\BIBentryALTinterwordstretchfactor}{4}
\providecommand{\BIBentryALTinterwordspacing}{\spaceskip=\fontdimen2\font plus
\BIBentryALTinterwordstretchfactor\fontdimen3\font minus \fontdimen4\font\relax}
\providecommand{\BIBforeignlanguage}[2]{{%
\expandafter\ifx\csname l@#1\endcsname\relax
\typeout{** WARNING: IEEEtran.bst: No hyphenation pattern has been}%
\typeout{** loaded for the language `#1'. Using the pattern for}%
\typeout{** the default language instead.}%
\else
\language=\csname l@#1\endcsname
\fi
#2}}
\providecommand{\BIBdecl}{\relax}
\BIBdecl

\bibitem{kodheli2021satellite}
O.~Kodheli \emph{et~al.}, ``Satellite communications in the new space era: A survey and future challenges,'' \emph{IEEE Commun. Surveys Tuts.}, vol.~23, no.~1, pp. 70--109, 1st Quart. 2021.

\bibitem{lin2021fivegspace}
X.~Lin, S.~Rommer, S.~Euler, E.~A. Yavuz, and R.~S. Karlsson, ``{5G} from space: An overview of {3GPP} non-terrestrial networks,'' \emph{IEEE Commun. Standards Mag.}, vol.~5, no.~4, pp. 147--153, Dec. 2021.

\bibitem{vazquez2016precoding}
M.~{\'A}. V{\'a}zquez \emph{et~al.}, ``Precoding in multibeam satellite communications: Present and future challenges,'' \emph{IEEE Wireless Commun.}, vol.~23, no.~6, pp. 88--95, Dec. 2016.

\bibitem{lin2021doppler}
X.~Lin, Z.~Lin, S.~E. L{\"o}wenmark, J.~Rune, and R.~S. Karlsson, ``Doppler shift estimation in {5G} new radio non-terrestrial networks,'' in \emph{Proc. IEEE Global Commun. Conf. (GLOBECOM)}, 2021, pp. 1--6.

\bibitem{3gpp38843}
{3GPP}, ``Study on artificial intelligence ({AI})/machine learning ({ML}) for {NR} air interface,'' 3rd Generation Partnership Project (3GPP), Technical Report TR 38.843, V18.0.0, 2023.

\bibitem{you2020massive}
L.~You \emph{et~al.}, ``Massive {MIMO} transmission for {LEO} satellite communications,'' \emph{IEEE J. Sel. Areas Commun.}, vol.~38, no.~8, pp. 1851--1865, Aug. 2020.

\bibitem{li2022downlink}
K.-X. Li \emph{et~al.}, ``Downlink transmit design for massive {MIMO} {LEO} satellite communications,'' \emph{IEEE Trans. Commun.}, vol.~70, no.~2, pp. 1014--1028, Feb. 2022.

\bibitem{guidotti2022location}
A.~Guidotti, C.~Amatetti, F.~Arnal, B.~Chamaillard, and A.~Vanelli-Coralli, ``Location-assisted precoding in {5G} {LEO} systems: Architectures and performances,'' in \emph{Proc. Joint Eur. Conf. Netw. Commun. \& 6G Summit (EuCNC/6G Summit)}, 2022, pp. 154--159.

\bibitem{zhang2021deep}
Y.~Zhang \emph{et~al.}, ``Deep learning-based channel prediction for {LEO} satellite massive {MIMO} communication system,'' \emph{IEEE Wireless Commun. Lett.}, vol.~10, no.~8, pp. 1835--1839, Aug. 2021.

\bibitem{ying2024deep}
M.~Ying, X.~Chen, Q.~Qi, and W.~Gerstacker, ``Deep learning-based joint channel prediction and multibeam precoding for {LEO} satellite {Internet of Things},'' \emph{IEEE Trans. Wireless Commun.}, vol.~23, no.~10, pp. 13\,946--13\,960, Oct. 2024.

\bibitem{hameed2026deep}
I.~Hameed \emph{et~al.}, ``Deep state-space modeling of channel dynamics for {CSI} prediction in {LEO} non-terrestrial networks,'' \emph{IEEE Trans. Veh. Technol.}, vol.~75, no.~7, pp. 13\,128--13\,141, Jul. 2026.

\bibitem{truong2013effects}
K.~T. Truong and R.~W. Heath, ``Effects of channel aging in massive {MIMO} systems,'' \emph{J. Commun. Netw.}, vol.~15, no.~4, pp. 338--351, 2013.

\bibitem{kaul2012real}
S.~Kaul, R.~Yates, and M.~Gruteser, ``Real-time status: How often should one update?'' in \emph{Proc. IEEE INFOCOM}, Mar. 2012, pp. 2731--2735.

\bibitem{yates2021age}
R.~D. Yates \emph{et~al.}, ``Age of information: An introduction and survey,'' \emph{IEEE J. Sel. Areas Commun.}, vol.~39, no.~5, pp. 1183--1210, May 2021.

\bibitem{omid2025reinforcement}
Y.~Omid, M.~Aristodemou, S.~Lambotharan, M.~Derakhshani, and L.~Hanzo, ``Reinforcement learning-based downlink transmit precoding for mitigating the impact of delayed {CSI} in satellite systems,'' \emph{IEEE Trans. Commun.}, vol.~73, no.~11, pp. 11\,814--11\,827, Nov. 2025.

\bibitem{aristodemou2026multi}
M.~Aristodemou, Y.~Omid, S.~Lambotharan, M.~Derakhshani, and L.~Hanzo, ``Multi-agent reinforcement learning counteracts delayed {CSI} in multi-satellite systems,'' \emph{IEEE Trans. Veh. Technol.}, 2026, early access.

\bibitem{zhu2026toward}
Y.~Zhu \emph{et~al.}, ``Toward multi-satellite cooperative transmission: A joint framework for {CSI} acquisition, feedback, and phase synchronization,'' arXiv:2603.28195, 2026.

\bibitem{wen2018deep}
C.-K. Wen, W.-T. Shih, and S.~Jin, ``Deep learning for massive {MIMO} {CSI} feedback,'' \emph{IEEE Wireless Commun. Lett.}, vol.~7, no.~5, pp. 748--751, Oct. 2018.

\bibitem{10683207}
J.~Jalali, J.~Roa, Y.~Song, R.~Zhao, and B.~Sheen, ``Fast best beam prediction and overhead reduction for 6g networks: A deep learning approach,'' in \emph{2024 IEEE 99th Veh. Technol. Conf. (VTC2024-Spring)}, 2024, pp. 01--06.

\bibitem{wang2019deep}
T.~Wang, C.-K. Wen, S.~Jin, and G.~Y. Li, ``Deep learning-based {CSI} feedback approach for time-varying massive {MIMO} channels,'' \emph{IEEE Wireless Commun. Lett.}, vol.~8, no.~2, pp. 416--419, Apr. 2019.

\bibitem{sohrabi2021deep}
F.~Sohrabi, K.~M. Attiah, and W.~Yu, ``Deep learning for distributed channel feedback and multiuser precoding in {FDD} massive {MIMO},'' \emph{IEEE Trans. Wireless Commun.}, vol.~20, no.~7, pp. 4044--4057, Jul. 2021.

\bibitem{carpi2023precoding}
F.~Carpi \emph{et~al.}, ``Precoding-oriented massive {MIMO} {CSI} feedback design,'' in \emph{Proc. IEEE Int. Conf. Commun. (ICC)}, 2023, pp. 4973--4978.

\bibitem{carpi2026learned}
------, ``Learned precoding-oriented {CSI} feedback in multi-cell multi-user {MIMO} systems,'' \emph{IEEE Trans. Wireless Commun.}, vol.~25, pp. 2359--2372, 2026.

\bibitem{10556024}
Y.~Song \emph{et~al.}, ``Variable code size autoencoder ({VCSA}) meets {CSI} compression in model generalization,'' in \emph{2024 Int. Conf. Comput., Netw. Commun. (ICNC)}, 2024, pp. 209--214.

\bibitem{jindal2006mimo}
N.~Jindal, ``{MIMO} broadcast channels with finite-rate feedback,'' \emph{IEEE Trans. Inf. Theory}, vol.~52, no.~11, pp. 5045--5060, Nov. 2006.

\bibitem{bucchignani2026interpretability}
R.~Bucchignani, F.~Bagci, J.~Jalali, and N.~Devroye, ``Interpretability analysis of end-to-end learned {CSI} feedback for precoding-oriented massive {MIMO},'' arXiv:2611.04927, 2026.

\bibitem{3gpp38821}
{3GPP}, ``Solutions for {NR} to support non-terrestrial networks ({NTN}),'' 3rd Generation Partnership Project (3GPP), Technical Report TR 38.821, V16.0.0, 2019.

\bibitem{cho2014learning}
K.~Cho \emph{et~al.}, ``Learning phrase representations using {RNN} encoder--decoder for statistical machine translation,'' in \emph{Proc. Conf. Empirical Methods Natural Lang. Process. (EMNLP)}, 2014, pp. 1724--1734.

\bibitem{hochreiter1997long}
S.~Hochreiter and J.~Schmidhuber, ``Long short-term memory,'' \emph{Neural Comput.}, vol.~9, no.~8, pp. 1735--1780, Nov. 1997.

\bibitem{shi2011iteratively}
Q.~Shi, M.~Razaviyayn, Z.-Q. Luo, and C.~He, ``An iteratively weighted {MMSE} approach to distributed sum-utility maximization for a {MIMO} interfering broadcast channel,'' \emph{IEEE Trans. Signal Process.}, vol.~59, no.~9, pp. 4331--4340, Sep. 2011.

\bibitem{hu2021iterative}
Q.~Hu \emph{et~al.}, ``Iterative algorithm induced deep-unfolding neural networks: Precoding design for multiuser {MIMO} systems,'' \emph{IEEE Trans. Wireless Commun.}, vol.~20, no.~2, pp. 1394--1410, Feb. 2021.

\bibitem{bengio2013estimating}
Y.~Bengio, N.~L{\'e}onard, and A.~Courville, ``Estimating or propagating gradients through stochastic neurons for conditional computation,'' arXiv:1308.3432, 2013.

\bibitem{kingma2015adam}
D.~P. Kingma and J.~Ba, ``Adam: A method for stochastic optimization,'' in \emph{Proc. Int. Conf. Learn. Represent. (ICLR)}, 2015, arXiv:1412.6980.

\bibitem{peel2005vector}
C.~B. Peel, B.~M. Hochwald, and A.~L. Swindlehurst, ``A vector-perturbation technique for near-capacity multiantenna multiuser communication---{Part I}: Channel inversion and regularization,'' \emph{IEEE Trans. Commun.}, vol.~53, no.~1, pp. 195--202, Jan. 2005.

\bibitem{gu2022efficiently}
A.~Gu, K.~Goel, and C.~R{\'e}, ``Efficiently modeling long sequences with structured state spaces,'' in \emph{Proc. Int. Conf. Learn. Represent. (ICLR)}, 2022.

\bibitem{vandermaaten2008visualizing}
L.~van~der Maaten and G.~Hinton, ``Visualizing data using t-{SNE},'' \emph{J. Mach. Learn. Res.}, vol.~9, pp. 2579--2605, Nov. 2008.

\bibitem{3gpp38811}
{3GPP}, ``Study on {New Radio} ({NR}) to support non-terrestrial networks,'' 3rd Generation Partnership Project (3GPP), Technical Report TR 38.811, V15.4.0, 2020.

\bibitem{abdi2003new}
A.~Abdi, W.~C. Lau, M.-S. Alouini, and M.~Kaveh, ``A new simple model for land mobile satellite channels: First- and second-order statistics,'' \emph{IEEE Trans. Wireless Commun.}, vol.~2, no.~3, pp. 519--528, May 2003.

\end{thebibliography}

\end{document}